\documentclass[11pt]{article}
\usepackage[T1]{fontenc}
\usepackage[letterpaper,margin=1in]{geometry}
\usepackage{amsmath,amssymb,amsthm,mathtools,lmodern}
\usepackage{microtype,graphicx,booktabs,enumitem,array,placeins,float,tikz}
\usetikzlibrary{arrows.meta}
\usepackage[hidelinks,bookmarksnumbered,pdfauthor={Dongchen Li},pdftitle={The Sharp Order-Selection Prophet Inequality}]{hyperref}
\usepackage{bookmark}

\newtheorem{theorem}{Theorem}
\newtheorem{proposition}{Proposition}[section]
\newtheorem{lemma}[proposition]{Lemma}

\theoremstyle{definition}
\newtheorem{remark}[proposition]{Remark}

\newcommand{\E}{\mathbb E}
\newcommand{\PP}{\mathbb P}
\newcommand{\R}{\mathbb R}
\newcommand{\OPToff}{\mathrm{OPT}^{\mathrm{off}}}
\newcommand{\OPTon}{\mathrm{OPT}^{\mathrm{on}}}
\newcommand{\tauon}{\tau^{\mathrm{on}}}
\newcommand{\tauoff}{\tau^{\mathrm{off}}}
\newcommand{\dd}{\,\mathrm d}
\newcommand{\file}[1]{\texttt{\detokenize{#1}}}
\newcommand{\arxiv}[1]{\href{https://arxiv.org/abs/#1}{arXiv:#1}}
\newcommand{\iid}{\mathrm{iid}}

\newcommand{\lead}[1]{\par\medskip\noindent\textbf{#1.}\enspace}

\allowdisplaybreaks[1]

\title{The Sharp Order-Selection Prophet Inequality\footnote{This second arXiv
version improves the exposition throughout and acknowledges the independent and
concurrent works of Peng and Tang~\cite[v2]{pt26} and Singhal~\cite{singhal26}.}}
\author{Dongchen Li\\[2pt]
\small School of Computing and Data Science, The University of Hong Kong\\
\small \texttt{dongchen.li@connect.hku.hk}}
\date{}

\begin{document}
\maketitle

\begin{abstract}
In the order-selection prophet inequality, a gambler knows the distributions of
$n$ independent nonnegative variables $X_1,\ldots,X_n$, picks an inspection
order $\pi$ in advance, and irrevocably accepts at most one value. We prove
that the optimal competitive ratio against $\E[\max_i X_i]$ is the i.i.d.\
constant $\Gamma^\star\approx 0.74544033$, with finite-$n$ bound
$\Gamma^\star+1/(800n)$. More generally, any offline single-item rule $\tauoff$
admits an online strategy $(\pi,\tauon)$ (accepting $\pi(\tauon)$) with
$\PP(\pi(\tauon)=i\mid X_i)=(\Gamma^\star+1/(800n))\,\PP(\tauoff=i\mid X_i)$
a.s.\ for all $i$. Derandomization gives a deterministic polynomial-time
algorithm for rational inputs; given a scale estimate, $3200n^2+1$ nonadaptive
queries per item attain $\Gamma^\star+\Omega(1/n)$ in general. The general and
i.i.d.\ ratios $R_n,R_n^{\iid}$ satisfy
$\Gamma^\star+1/(800n)\le R_n\le R_n^{\iid}<\Gamma^\star+3/n$, yet differ at
$n=2$ ($R_2=4/5$, $R_2^{\iid}=(2+\sqrt{2})/4$).

Within the arrival-time framework, two independent, concurrent 2026 preprints
also attain $\Gamma^\star$: Peng and Tang (v2) construct a local allocation
kernel via a Green-function correction, while Singhal balances item speeds via
Brouwer's fixed-point theorem. By contrast, we use a weight-adjustment method
with an explicit rational priority rule. Linearizing each item's load (total
arrival probability across thresholds) via a supporting tangent yields a
rational priority key. Greedily raising the weight of any item with load above
$1$ shifts its thresholds earlier while weakly raising other loads; a weighted
load inequality proves termination in $O(n^3\log(n+1))$ updates, giving our
algorithm, $1/(800n)$ margin, and transfer theorem.
\end{abstract}

\section{Introduction}

Prophet inequalities compare a gambler, who knows the distributions of $n$
independent nonnegative random variables and must decide irrevocably whether to
accept each value upon inspecting it, with a prophet who observes all $n$
realizations in advance and selects their maximum. How much of the prophet's
advantage disappears when the gambler may choose the inspection order before
seeing any values?

When the variables are independent and identically distributed (i.i.d.), the
inspection order is irrelevant. The finite-horizon comparison of Hill and
Kertz~\cite{hk}, the asymptotic limit identified by Kertz~\cite{kertz}, and the
matching quantile-threshold strategy of Correa et al.~\cite{cfhov} establish
that the optimal worst-case competitive ratio in the i.i.d.\ setting is the
constant $\Gamma^\star\approx 0.745440332114$. Because i.i.d.\ instances form a
special case of order selection, $\Gamma^\star$ is an automatic upper bound on
the worst-case competitive ratio even when the order can be chosen freely. The
central question is whether this i.i.d.\ benchmark is tight for arbitrary
independent distributions.

A major line of progress began with the arrival-time design framework of Peng
and Tang~\cite{pt22} (guaranteeing roughly $0.7251$), which Bubna and
Chiplunkar~\cite{bc} extended with item-dependent threshold functions to reach
$0.7258$. Subsequently, Peng and Tang~\cite[v1, Theorem~6.1]{pt26} formulated
local allocation kernels within this framework and obtained a competitive ratio
of $0.74500001$. In this paper, we prove that the optimal worst-case
competitive ratio is exactly $\Gamma^\star$, and we establish a stronger
finite-$n$ guarantee of $\Gamma^\star+1/(800n)$, an exact transfer theorem for
arbitrary offline single-item selection rules, a deterministic polynomial-time
algorithm for explicitly listed rational distributions, a nonadaptive
finite-query algorithm for general distributions, and the exact $\Theta(1/n)$
finite-$n$ convergence rate together with a strict separation between general
and i.i.d.\ instances already at $n=2$.

\paragraph{Independent and concurrent work.}
Two recent preprints independently and concurrently establish the sharp
constant $\Gamma^\star$ within the arrival-time framework, via distinct
methodologies:
\begin{itemize}[leftmargin=*,itemsep=3pt,topsep=4pt]
\item \emph{Local allocation kernels (Peng and Tang~\cite[v2, Theorem~6.2]{pt26}).}
Building on the earlier version of their preprint~\cite[v1, Theorem~6.1]{pt26}
(which proved a competitive ratio of $0.74500001$), Peng and Tang add a
second-variation Green-function correction to their baseline kernel, yielding
a single universal local allocation kernel applied independently to each item
that achieves $\Gamma^\star$.
\item \emph{Fixed-point speed balancing (Singhal~\cite[Theorem~1]{singhal26}).}
Singhal lets each item's qualifying quantile grow linearly at an item-specific
speed and chooses the speeds jointly across the instance via Brouwer's
fixed-point theorem so that a speed-weighted average load comes arbitrarily
close to the maximum load, obtaining $\Gamma^\star+3\cdot 10^{-8}/n$.
\end{itemize}
Our work takes a third, constructive route: rather than synthesizing a
universal local allocation kernel or invoking a nonconstructive fixed-point
theorem, we linearize the arrival-load functional with a supporting tangent
line to obtain an explicit rational priority key and greedily adjust auxiliary
item weights in $O(n^3\log(n+1))$ discrete weight updates. Because the
schedule is built constructively by rational arithmetic and applies to any
offline selection probabilities, this approach directly yields our
deterministic polynomial-time algorithm (Theorem~\ref{thm:time}), our
nonadaptive finite-query algorithm (Theorem~\ref{thm:oracle}), the $1/(800n)$
finite-$n$ margin (Theorem~\ref{thm:main}), and our transfer theorem for
arbitrary offline single-item selection rules (Theorem~\ref{thm:transfer}).

\subsection{Model and main results}\label{sec:results}

We adopt the order-selection model of Peng and Tang~\cite[Section~2]{pt26}.
Write $[n]=\{1,\ldots,n\}$, and let $X_1,\ldots,X_n$ be independent
nonnegative random variables with known cumulative distribution functions
(CDFs) $F_1,\ldots,F_n$ ($n\ge 1$), where $F_i(x)=\PP(X_i\le x)$ and
$F_i(x-)=\PP(X_i<x)$. We assume throughout that
$0<\E[\max_{i\in[n]} X_i]<\infty$ (equivalently, $\E[X_i]<\infty$ for all $i$
and not all $X_i$ are identically zero), and call $(n,F_1,\ldots,F_n)$ an
\emph{instance}. Before observing any realization, the gambler chooses a
permutation $\pi=(\pi(1),\ldots,\pi(n))$ of $[n]$, possibly randomized via a
random seed $\xi$ independent of $(X_1,\ldots,X_n)$ (so $\pi$ is
$\sigma(\xi)$-measurable). Observing $X_{\pi(1)},\ldots,X_{\pi(n)}$
sequentially, the gambler selects at most one item using a \emph{stopping time}
$\tauon\in[n]\cup\{\infty\}$ adapted to the history filtration
$\mathcal F_k=\sigma(\xi,X_{\pi(1)},\ldots,X_{\pi(k)})$---that is,
$\{\tauon=k\}\in\mathcal F_k$ for all $k\in[n]$---with the convention
$\pi(\infty)=\infty$ and $X_\infty=0$. We call $(\pi,\tauon)$ an
\emph{admissible online strategy}, with expected reward $\E[X_{\pi(\tauon)}]$.

Denote the prophet's offline optimum and the gambler's optimal online value by
\[
 \OPToff=\E\Bigl[\max_{i\in[n]} X_i\Bigr]\in(0,\infty),
 \qquad
 \OPTon=\sup_{(\pi,\tauon)}\E\bigl[X_{\pi(\tauon)}\bigr],
\]
where the supremum ranges over all admissible online strategies $(\pi,\tauon)$.
A particularly simple subclass consists of \emph{deterministic threshold
strategies}: given a deterministic permutation $\pi$ of $[n]$ and a threshold
vector $\boldsymbol\theta=(\theta_1,\ldots,\theta_n)\in\R_{\ge 0}^n$, the
associated threshold stopping time accepts the first realization meeting its
threshold,
\[
 \tau_{\pi,\boldsymbol\theta}=\min\bigl\{k\in[n] : X_{\pi(k)}\ge\theta_k\bigr\}
 \qquad (\text{with }\min\varnothing=\infty).
\]

Let $K>0$ be the unique positive solution to
\begin{equation}\label{eq:K-def}
  \int_0^1\frac{\dd v}{K+v(1-\log v)}=1,
  \qquad \Gamma^\star=\frac{1}{1+K}=0.745440332114\ldots\,,
\end{equation}
with the convention $0\log 0=0$. The integral in~\eqref{eq:K-def} is
continuous and strictly decreasing in $K>0$, tending to $\infty$ as
$K\downarrow 0$ and to $0$ as $K\to\infty$, so $K$ and $\Gamma^\star$ are uniquely
determined.

Our first main result determines the optimal worst-case competitive ratio of
the order-selection prophet inequality and shows that deterministic threshold
strategies already achieve an explicit finite-$n$ improvement of order $1/n$.

\begin{theorem}[Sharp order-selection prophet inequality]\label{thm:main}
For every instance there exists a deterministic permutation $\pi$ of $[n]$ and
a threshold vector $\boldsymbol\theta=(\theta_1,\ldots,\theta_n)\in\R_{\ge 0}^n$
whose stopping time $\tauon=\tau_{\pi,\boldsymbol\theta}$ satisfies
\[
 \E\bigl[X_{\pi(\tauon)}\bigr]\ge \left(\Gamma^\star+\frac{1}{800n}\right)\OPToff.
\]
In particular,
\begin{equation}\label{main}
 \OPTon\ge \left(\Gamma^\star+\frac{1}{800n}\right)\OPToff,\qquad
 \inf_{n,\,F_1,\ldots,F_n}\frac{\OPTon}{\OPToff}=\Gamma^\star .
\end{equation}
The infimum is unchanged if the variables are restricted to be i.i.d.\ with
finite support and rational values and probabilities.
\end{theorem}

The lower bound in Theorem~\ref{thm:main} is a special case of a stronger
transfer theorem for arbitrary offline single-item selection rules. Formally,
an \emph{offline selection rule} is a (possibly randomized) random index
$\tauoff\in[n]\cup\{\infty\}$ defined on the same probability space as
$(X_1,\ldots,X_n)$ (where $\tauoff=\infty$ selects nothing, with $X_\infty=0$),
with conditional selection probabilities
\[
 b_i(x)=\PP(\tauoff=i\mid X_i=x)\in[0,1]\qquad (i\in[n]).
\]
For the prophet's offline maximum rule $\tauoff=\min\arg\max_{j\in[n]} X_j$
(breaking ties by smallest index), independence gives the explicit formula
\begin{equation}\label{eq:bi-max}
 b_i(x)=\prod_{j<i}F_j(x-)\prod_{j>i}F_j(x)
 \qquad
 \Bigl(=\PP\bigl(x\ge\max_{j\ne i}X_j\bigr)=\prod_{j\ne i}F_j(x)
       \ \text{for continuous } F_j\Bigr).
\end{equation}
Theorem~\ref{thm:transfer} reproduces every $b_i(x)$ online up to any factor
$G$ in a narrow interval starting at $\Gamma^\star+1/(800n)$ (noting
$0.00125=1/800$; allowing the interval lets Theorem~\ref{thm:time} choose a
rational approximation to $\Gamma^\star$).

\begin{theorem}[Transfer of offline selection probabilities]\label{thm:transfer}
Let $\tauoff\in[n]\cup\{\infty\}$ be any offline selection rule, with
$b_i(x)=\PP(\tauoff=i\mid X_i=x)$. Then for every
$G\in[\Gamma^\star+0.00125/n,\,\Gamma^\star+0.0012501/n]$, there exists an admissible online strategy
$(\pi,\tauon)$ satisfying
\[
 \PP\bigl(\pi(\tauon)=i\mid X_i=x\bigr)=G\,b_i(x)
 \qquad\text{for $F_i$-almost every $x$ and every } i\in[n].
\]
\end{theorem}

Taking $\tauoff=\min\arg\max_{j\in[n]} X_j$ in Theorem~\ref{thm:transfer}
immediately yields
\[
 \E\bigl[X_{\pi(\tauon)}\bigr]
 =\sum_{i=1}^n \E\bigl[X_i\,\PP(\pi(\tauon)=i\mid X_i)\bigr]
 =G\sum_{i=1}^n \E\bigl[X_i\,b_i(X_i)\bigr]
 =G\,\E[X_{\tauoff}]=G\,\OPToff,
\]
and Proposition~\ref{prop:bellman} upgrades $(\pi,\tauon)$ to a deterministic
threshold strategy $(\pi',\boldsymbol\theta)$.

On the algorithmic side, our constructive proof yields a deterministic
polynomial-time algorithm for explicitly listed rational distributions, and a
nonadaptive finite-query algorithm for general distributions.

\begin{theorem}[Deterministic polynomial-time algorithm]\label{thm:time}
For explicitly listed rational distributions, a deterministic permutation
$\pi$ and threshold vector $\boldsymbol\theta=(\theta_1,\ldots,\theta_n)$
attaining the lower bound in Theorem~\ref{thm:main} can be computed in time
polynomial in the binary input length.
\end{theorem}

In particular, after discretizing each item's threshold range into $N=24000n$
blocks, the core weight-adjustment loop terminates in fewer than
$5.76\times 10^8\,n^3(20+2\lceil\log_2 n\rceil)=O(n^3\log(n+1))$ single-block
updates (Proposition~\ref{prop:run}); for $D$ total support entries across the
$n$ distributions, the arithmetic loop takes $O(n^5\log^2(n+1))$ arithmetic
operations after $O(D^2+DN)$ setup (Proposition~\ref{prop:derand}).

Throughout the paper, we write $u_+=[u]_+=\max(u,0)$ for the positive part.

\begin{theorem}[Finite-query order selection for general distributions]\label{thm:oracle}
Let $A$ be a known scale satisfying $\OPToff\le A\le 2n\,\OPToff$, and set
$J=3200n^2$ and $H=6\cdot 3200\,n^3(J+2)J$. Suppose an algorithm receives
$n(J+1)$ nonadaptive replies approximating the left-limit cumulative
probabilities and scaled tail expectations
\[
 F_{ik}=\PP\bigl(X_i<kA/J\bigr)\quad (i\in[n],\;1\le k\le J),
 \qquad
 q_i=\frac{\E\bigl[(X_i-A)_+\bigr]}{JA}\quad (i\in[n]),
\]
with each queried value $z\in\{F_{ik},q_i\}$ ($i\in[n]$, $1\le k\le J$) given
as an integer $b\in[0,H]$ satisfying $|b/H-z|\le 1/H$ (at most
$39+7\lceil\log_2 n\rceil$ bits per reply). Then deterministic rational
postprocessing outputs a deterministic permutation $\pi$ and threshold vector
$\boldsymbol\theta\in\R_{\ge 0}^n$ (with entries rational multiples of $A$)
whose stopping time $\tauon=\tau_{\pi,\boldsymbol\theta}$ satisfies
\[
 \E\bigl[X_{\pi(\tauon)}\bigr]\ge
 \begin{cases}
  \bigl(\Gamma^\star+\frac{1}{12800n}\bigr)\OPToff & \text{for general } A\in[\OPToff,2n\,\OPToff],\\[4pt]
  \bigl(\Gamma^\star+\frac{1}{3200n}\bigr)\OPToff  & \text{when } A=\sum_{i=1}^n\E[X_i],\\[4pt]
  \bigl(\Gamma^\star+\frac{1}{1600n}\bigr)\OPToff  & \text{when } A=\sum_{i=1}^n\E[X_i]\text{ with exact queries.}
 \end{cases}
\]
(In the third case, the algorithm runs with exact arithmetic on the unrounded
queries; recomputing Bellman thresholds for $\pi$ can only improve the reward.)
\end{theorem}

Finally, we characterize how fast the worst-case competitive ratio for $n$
items converges to its asymptotic limit $\Gamma^\star$, and we determine the exact
two-item constants. For each fixed $n\ge 1$, define the worst-case competitive
ratios over arbitrary independent distributions and over i.i.d.\ distributions
by
\[
 R_n=\inf_{F_1,\ldots,F_n}\frac{\OPTon}{\OPToff},
 \qquad
 R_n^{\iid}=\inf_{F_1=\cdots=F_n}\frac{\OPTon}{\OPToff}.
\]

\begin{theorem}[Finite-$n$ convergence rate]\label{thm:finite}
For every $n\ge 1$,
\[
 \Gamma^\star+\frac{1}{800n}\le R_n\le R_n^{\iid}
 \le \Gamma^\star+\frac{\Gamma^\star}{n(1-\Gamma^\star)}<\Gamma^\star+\frac{3}{n}.
\]
In particular, both $R_n$ and $R_n^{\iid}$ converge to $\Gamma^\star$ from above at rate
$\Theta(1/n)$.
\end{theorem}

\begin{theorem}[Exact two-item competitive ratios]\label{thm:two}
For $n=2$,
\[
 R_2=\frac{4}{5},\qquad R_2^{\iid}=\frac{2+\sqrt{2}}{4}.
\]
\end{theorem}

Theorem~\ref{thm:two} shows that although general order selection and the
i.i.d.\ model share the same asymptotic competitive ratio $\Gamma^\star$ (and the same
$\Theta(1/n)$ convergence rate in Theorem~\ref{thm:finite}), they do \emph{not}
have the same worst-case competitive ratio at fixed finite $n$: already for
$n=2$, $R_2 = 0.8 < 0.8535\ldots = R_2^{\iid}$. Consequently, a black-box
reduction from an $n$-item heterogeneous instance to an $n$-item i.i.d.\
instance with the same $\OPToff$ and no larger $\OPTon$ is impossible in
general. In fact, Proposition~\ref{prop:max-law} shows that even replacing a
two-item instance $(X_1,X_2)$ by an i.i.d.\ limit ($m$ i.i.d.\ variables with
CDF $(F_1F_2)^{1/m}$ as $m\to\infty$, preserving the \emph{exact same
distribution of the maximum}) can strictly increase the optimal online value.

\subsection{Technical overview: how tangent linearization and weight adjustment work}\label{sec:intuition}

Why is the sharp ratio $\Gamma^\star$ delicate to reach for heterogeneous
distributions, and how does our weight-adjustment method obtain
$\Gamma^\star+1/(800n)$ constructively? We summarize the core intuition and
key constraints of each stage of the proof, leaving all derivations to
Sections~\ref{sec:labels}--\ref{sec:grid}.

\begin{figure}[H]
\centering
\begin{tikzpicture}[>=Stealth,
  blk1/.style={draw=blue!55!black,line width=0.55pt,fill=blue!13,minimum height=0.52cm,inner sep=0pt,outer sep=0pt,font=\scriptsize},
  blk2/.style={draw=orange!70!black,line width=0.55pt,fill=orange!16,minimum height=0.52cm,inner sep=0pt,outer sep=0pt,font=\scriptsize},
  blk3/.style={draw=teal!65!black,line width=0.55pt,fill=teal!14,minimum height=0.52cm,inner sep=0pt,outer sep=0pt,font=\scriptsize},
  blk1sel/.style={blk1,fill=blue!24},
  blk2sel/.style={blk2,fill=orange!28},
  blk3sel/.style={blk3,fill=teal!25}]

  % Step 1 title (flush left at x=0)
  \node[anchor=west,inner sep=0pt,font=\footnotesize\bfseries] at (0.00,5.52)
    {Step 1: Partition each item's threshold range $y\in[0,1]$ into $N$ blocks (strict $\to$ loose)};

  % Item 1 strip
  \node[anchor=west,inner sep=0pt,font=\footnotesize,blue!60!black] at (0.00,4.76) {Item $1$:};
  \foreach \k/\lbl [count=\j from 0] in {1/{$1$},2/{$2$},3/{$3$},4/{$\cdots$},5/{$N$}}{
    \node[blk1,minimum width=1.70cm] at ({2.25+\j*1.70},4.76) {\lbl};
  }
  % Item 2 strip
  \node[anchor=west,inner sep=0pt,font=\footnotesize,orange!70!black] at (0.00,4.08) {Item $2$:};
  \foreach \k/\lbl [count=\j from 0] in {1/{$1$},2/{$2$},3/{$3$},4/{$\cdots$},5/{$N$}}{
    \node[blk2,minimum width=1.70cm] at ({2.25+\j*1.70},4.08) {\lbl};
  }
  % Item 3 strip
  \node[anchor=west,inner sep=0pt,font=\footnotesize,teal!65!black] at (0.00,3.40) {Item $3$:};
  \foreach \k/\lbl [count=\j from 0] in {1/{$1$},2/{$2$},3/{$3$},4/{$\cdots$},5/{$N$}}{
    \node[blk3,minimum width=1.70cm] at ({2.25+\j*1.70},3.40) {\lbl};
  }

  % Threshold direction axis on right
  \draw[->,black!70] (10.55,4.16) -- (13.45,4.16);
  \node[above,font=\scriptsize,black!75] at (12.00,4.20) {$y: 0 \to 1$};
  \node[below,align=center,font=\scriptsize,black!70] at (12.00,4.10)
    {strict threshold $\to$\\loose threshold};

  % Transition arrow from Step 1 to Step 2
  \draw[->,thick,black!75] (5.65,2.96) -- (5.65,2.28);
  \node[right,align=left,font=\scriptsize,black!80] at (5.85,2.62)
    {interleave all items' blocks into one global schedule\\
     (preserving each item's internal order)};

  % Step 2 title (flush left at x=0)
  \node[anchor=west,inner sep=0pt,font=\footnotesize\bfseries] at (0.00,1.94)
    {Step 2: Global interleaved schedule and independent arrival sampling};

  % Interleaved global schedule: 9 blocks spanning exact [0.00, 13.50]
  \node[blk2sel,minimum width=1.50cm] (s1) at (0.75,0.56)  {Item $2$};
  \node[blk1,minimum width=1.50cm]    (s2) at (2.25,0.56)  {Item $1$};
  \node[blk2,minimum width=1.50cm]    (s3) at (3.75,0.56)  {Item $2$};
  \node[blk3,minimum width=1.50cm]    (s4) at (5.25,0.56)  {Item $3$};
  \node[blk1sel,minimum width=1.50cm] (s5) at (6.75,0.56)  {Item $1$};
  \node[blk2,minimum width=1.50cm]    (s6) at (8.25,0.56)  {Item $2$};
  \node[blk3sel,minimum width=1.50cm] (s7) at (9.75,0.56)  {Item $3$};
  \node[draw=black!50,line width=0.55pt,fill=black!6,minimum height=0.52cm,minimum width=1.50cm,inner sep=0pt,outer sep=0pt,font=\scriptsize] (s8) at (11.25,0.56) {$\cdots$};
  \node[blk1,minimum width=1.50cm]    (s9) at (12.75,0.56) {Item $1$};

  % Draw closed thick highlight borders ON TOP of all adjacent blocks
  \draw[line width=1.6pt,orange!80!black] (s1.south west) rectangle (s1.north east);
  \draw[line width=1.6pt,blue!70!black]   (s5.south west) rectangle (s5.north east);
  \draw[line width=1.6pt,teal!75!black]   (s7.south west) rectangle (s7.north east);

  % Sampled label markers above
  \draw[->,thick,orange!75!black] (0.75,1.24) -- (0.75,0.90);
  \node[above,inner sep=1pt,font=\scriptsize,orange!75!black] at (0.75,1.26) {sampled by $2$};
  \draw[->,thick,blue!65!black] (6.75,1.24) -- (6.75,0.90);
  \node[above,inner sep=1pt,font=\scriptsize,blue!65!black] at (6.75,1.26) {sampled by $1$};
  \draw[->,thick,teal!70!black] (9.75,1.24) -- (9.75,0.90);
  \node[above,inner sep=1pt,font=\scriptsize,teal!70!black] at (9.75,1.26) {sampled by $3$};

  % Progress arrow below Step 2
  \draw[->,black!70] (0.00,0.06) -- (13.50,0.06);
  \node[below,font=\scriptsize,black!75] at (6.75,0.00)
    {global schedule order (cumulative offline mass $t\in[0,T]$, Section~\ref{sec:labels})};

  % Step 3 title (flush left at x=0)
  \node[anchor=west,inner sep=0pt,font=\footnotesize\bfseries] at (0.00,-0.82)
    {Step 3: Resulting online inspection order (fixed before seeing any values)};

  % Three execution boxes spanning exact [0.00, 13.50]
  \node[blk2,rounded corners=2pt,minimum width=3.70cm,inner sep=3pt] (e1) at (1.85,-1.44)
    {Inspect Item $2$};
  \node[blk1,rounded corners=2pt,minimum width=3.70cm,inner sep=3pt] (e2) at (6.75,-1.44)
    {Inspect Item $1$};
  \node[blk3,rounded corners=2pt,minimum width=3.70cm,inner sep=3pt] (e3) at (11.65,-1.44)
    {Inspect Item $3$};
  \draw[->,thick,shorten >=3pt,shorten <=3pt] (e1.east) -- (e2.west);
  \draw[->,thick,shorten >=3pt,shorten <=3pt] (e2.east) -- (e3.west);
\end{tikzpicture}
\caption{From per-item threshold ranges to a global interleaved schedule and an
online inspection order. Each item's threshold interval $[0,1]$ is partitioned
into $N$ threshold blocks, all blocks are interleaved into one global schedule,
and each item independently samples at most one block (thick borders) to fix
its arrival position and acceptance rule.}\label{fig:blocks}
\end{figure}
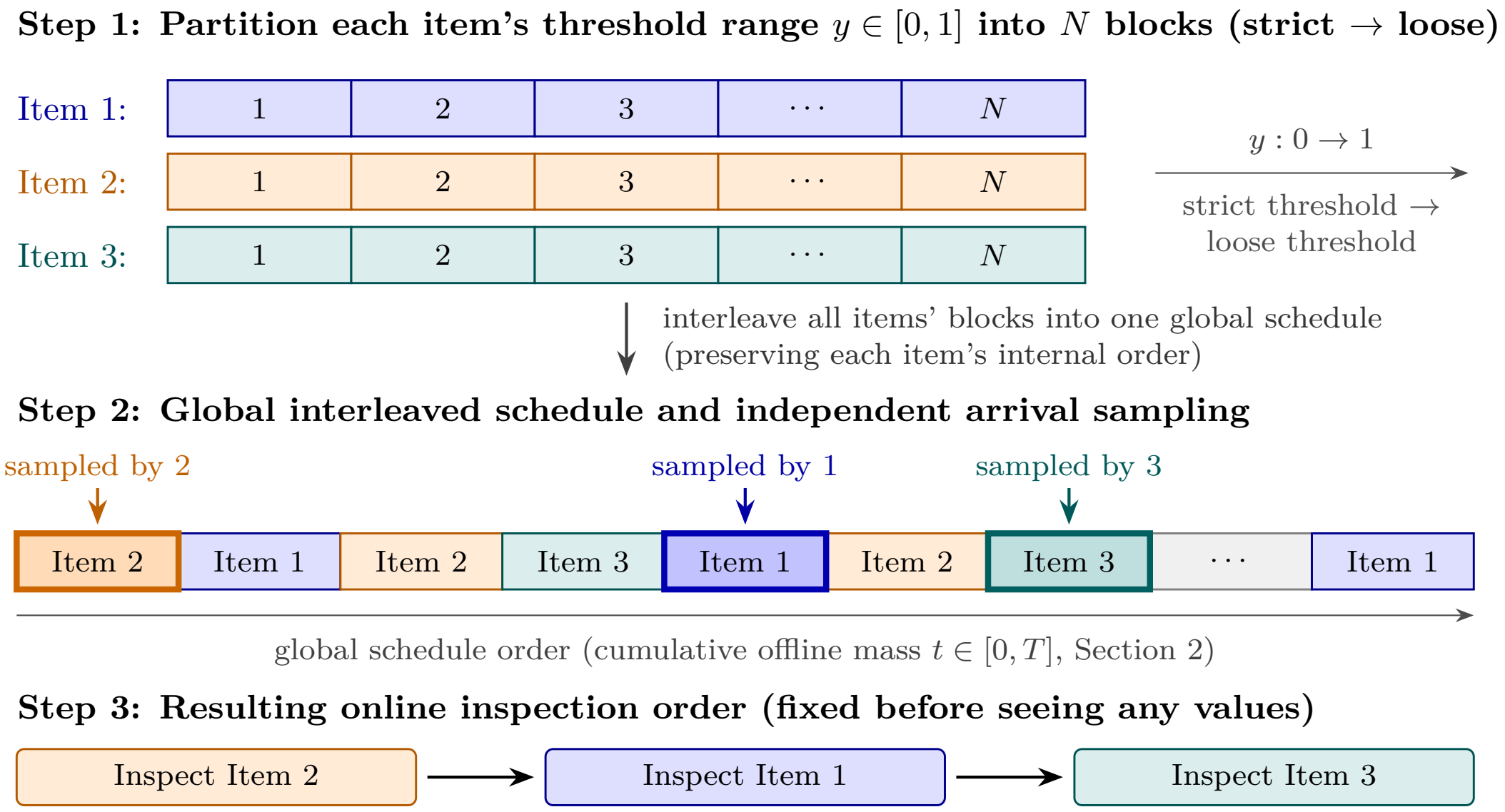

\lead{1. Pointwise selection-probability reduction and arrival schedules (Section~\ref{sec:labels})}
To guarantee $\E[X_{\pi(\tauon)}]\ge z\,\OPToff$, it suffices by the standard
item-wise reduction in prophet inequalities~\cite{pt22,bc,pt26} to match the
offline maximum rule $\tauoff=\min\arg\max_{j\in[n]} X_j$ (and analogously any
offline selection rule $\tauoff$ for Theorem~\ref{thm:transfer}) at every item
and every realized value:
\[
 \PP\bigl(\pi(\tauon)=i\mid X_i=x\bigr)
 = z\,\PP\bigl(\tauoff=i\mid X_i=x\bigr)
 = z\,b_i(x)
\]
for $F_i$-almost every $x$ and every $i\in[n]$.
To implement this identity via independent arrival times, we parameterize each
item's acceptance threshold by $y\in[0,1]$ through the event $b_i(X_i)>1-y$:
as $y$ increases from $0$ to $1$, the threshold $1-y$ relaxes from strict to
loose, and its acceptance probability $q_i(y)=\PP(b_i(X_i)>1-y)$ is
nondecreasing in $y$. Discretizing $[0,1]$ into $N=24000n$ threshold blocks per
item, we interleave all items' blocks into a single global schedule while
keeping each item's own blocks in strict-to-loose order. Before observing any
values, each item independently samples at most one block from the schedule to
fix its inspection position and acceptance threshold (implemented via a
block-averaged acceptance probability in Section~\ref{sec:labels};
Figure~\ref{fig:blocks}).

Once a global schedule is fixed, scanning it determines the exact sampling
probability required at each block to achieve the item-wise target $z\,b_i(x)$
(Lemma~\ref{lem:labels}); summing these probabilities over item $i$'s blocks
gives item $i$'s \emph{load} $L_i(z)$. Attaining competitive ratio $z$ therefore
reduces entirely to constructing a global schedule satisfying the $n$
feasibility constraints
\[
 L_i(z)\le 1 \qquad \forall\, i\in[n].
\]

\lead{2. Balancing loads constructively via auxiliary weights (Section~\ref{list})}
Moving a block of item $i$ earlier in the global schedule weakly reduces its
own load $L_i$ while weakly raising $L_j$ for every $j\ne i$
(Lemma~\ref{lem:load-move}). At the sharp i.i.d.\ limit $z=\Gamma^\star$, every
item sits tightly at $L_i=1$ with zero constant-order slack. A local allocation
kernel must control every possible single-item profile uniformly using one
fixed rule---requiring a delicate second-variation Green-function
correction~\cite[v2]{pt26} to close the gap left by the earlier kernel
of~\cite[v1]{pt26}---whereas choosing speeds via Brouwer's fixed-point
theorem~\cite{singhal26} balances loads nonconstructively.

Instead, we let overloaded items ($L_i>1$) borrow slack directly from
underloaded items ($L_j<1$) through an explicit discrete adjustment loop. We
assign each item an auxiliary weight $a_i>0$ and sort all blocks globally in
increasing order of an explicit rational priority key $r_{a_i}(q)$ (where $q$
is the block's acceptance probability) that decreases in $a_i$
(Section~\ref{list}). Starting from tiny weights, a greedy loop repeatedly
raises the weight of any overloaded item ($L_i(G)>1$) by one discrete
step---pulling one of its blocks earlier---until $L_i(G)\le 1$ holds for all
$i$. Writing $S=\sum_{i=1}^n a_i^2$, termination before $\sum_{i=1}^n a_i$
reaches $1$ follows from a contradiction between two bounds
(Proposition~\ref{prop:run}):
\begin{align}
 &\text{\emph{Near-saturation:}} &
 L_i(G)&>1-\frac{3}{N} \qquad\text{(every updated item $i$)},
 \nonumber\\
 &\text{\emph{Weighted Load Inequality:}} &
 \sum_{i=1}^n a_i\bigl(1+\tfrac{1}{2}a_i\bigr)\bigl(L_i(\Gamma^\star)-1\bigr)
 &\le -0.005\,S+\bigl(1+\tfrac{1}{2}S\bigr)\frac{9}{N}.
 \label{eq:intro-weighted}
\end{align}
When $\sum_{i=1}^n a_i=1$, Cauchy--Schwarz gives $S\ge 1/n$,
so~\eqref{eq:intro-weighted} enforces an aggregate slack of $\Omega(1/n)$ at
$\Gamma^\star$ (matching the $\Theta(1/n)$ finite-$n$ rate in
Theorem~\ref{thm:finite}, rather than an impossible constant slack). Meanwhile,
un-updated items retain tiny initial weights and contribute negligibly to the
weighted sum, while shifting near-saturation from $G=\Gamma^\star+1/(800n)$
down to $\Gamma^\star$ leaves strictly less slack once $N=24000n$ suppresses
the $O(1/N)$ discretization error below the $1/n$ margin. This forces
termination in $O(n^3\log(n+1))$ single-block updates
(Proposition~\ref{prop:run}).

\lead{3. Decoupling the weighted bound into a single-item certificate (Sections~\ref{sec:cost}--\ref{sec:grid})}
To prove~\eqref{eq:intro-weighted} without analyzing $n$ coupled items
simultaneously, Section~\ref{sec:cost} decouples the weighted sum into an
independent one-item bound in two steps:
\begin{enumerate}[leftmargin=*,itemsep=2pt,topsep=3pt]
\item \emph{Common-quantile coupling (Lemma~\ref{lem:common}):} disjointness of
the offline selection events $\{\tauoff=i\}$ and independence across items
yield a global upper bound that absorbs cross-item interactions through a
single shared parameter.
\item \emph{Supporting tangent and two-cost crossing (Lemmas~\ref{lem:tangent}
and~\ref{lem:crossing}):} in the continuous load representation of
Lemma~\ref{lem:load-move}, linearizing the concave integrand $D\mapsto 1-e^{-D}$
by a supporting tangent line splits each threshold's marginal cost into a
\emph{waiting cost} $Y_{a_i}(q)$ (defined in Section~\ref{list}) before it is
processed and a \emph{consumption cost} $q/(a_i x)$ afterward (where $x$ is the
current global priority key). These two costs cross precisely at our rational
priority key:
\[
 Y_{a_i}(q)=\frac{q}{a_i x}
 \iff
 x=\frac{q}{a_i Y_{a_i}(q)}=r_{a_i}(q)
\]
(Figure~\ref{fig:crossing} in Section~\ref{sec:cost}), so sorting by
$r_{a_i}(q)$ tracks the lower envelope $\min\{Y_{a_i}(q),\,q/(a_i x)\}$ up to
an $O(1/N)$ boundary error.
\end{enumerate}
Each item's bound then reduces to a scalar inequality in a single weight
$a\in(0,1]$ and acceptance probability $q\in[0,1]$ (Proposition~\ref{prop:scalar}),
which Section~\ref{sec:grid} and Appendix~\ref{app:cert} verify by a finite
directed-rounding integer computation.

\subsection{Bellman recursion and roadmap of the paper}\label{sec:roadmap}

We begin with the standard backward-induction characterization of $\OPTon$,
which explains both why deterministic threshold strategies suffice and why
direct dynamic programming is computationally intractable.

\begin{proposition}[Bellman characterization and sufficiency of determinism]\label{prop:bellman}
For $i\in[n]$ define $T_i(v)=\E[\max(X_i,v)]$. Set $\OPTon(\varnothing)=0$ and,
recursively for every nonempty subset $I\subseteq[n]$,
\[
 \OPTon(I)=\max_{i\in I}T_i\bigl(\OPTon(I\setminus\{i\})\bigr).
\]
Then $\OPTon=\OPTon([n])$. Moreover, choosing a maximizer at each step yields a
deterministic permutation $\pi$ of $[n]$ and Bellman thresholds
$\theta_k=\OPTon(\{\pi(k+1),\ldots,\pi(n)\})$ ($k\in[n]$) satisfying
$\E[X_{\pi(\tau_{\pi,\boldsymbol\theta})}]=\OPTon$; randomization over orders or
stopping times cannot improve on $\OPTon$.
\end{proposition}
\begin{proof}
For any fixed deterministic permutation $\pi$ of a subset $I\subseteq[n]$ of
size $m$, define the fixed-order continuation values backward by $v_m^\pi=0$
and $v_{k-1}^\pi=T_{\pi(k)}(v_k^\pi)$ for $k=m,\ldots,1$. Because the variables
are independent, the optimal continuation value after rejecting $X_{\pi(k)}$
depends only on the remaining suffix and equals $v_k^\pi$; backward induction
shows that accepting iff $X_{\pi(k)}\ge v_k^\pi$ is optimal for $\pi$ and
achieves expected reward $v_0^\pi$. Since each operator $v\mapsto T_i(v)$ is
nondecreasing, induction on $|I|$ shows that
\[
 \max_{\pi\text{ on }I} v_0^\pi
 =\max_{i\in I}\max_{\pi'\text{ on }I\setminus\{i\}} T_i(v_0^{\pi'})
 =\max_{i\in I} T_i\Bigl(\max_{\pi'\text{ on }I\setminus\{i\}} v_0^{\pi'}\Bigr)
 =\OPTon(I),
\]
and selecting a maximizer at each step constructs a deterministic permutation
$\pi$ of $[n]$ whose fixed-order continuation values satisfy
$v_k^\pi=\OPTon(\{\pi(k+1),\ldots,\pi(n)\})=\theta_k$. Finally, conditioning on
the independent seed $\xi$ shows that any admissible strategy $(\pi,\tauon)$
satisfies
$\E[X_{\pi(\tauon)}]=\E_\xi[\E[X_{\pi(\tauon)}\mid\xi]]\le \OPTon([n])$.
\end{proof}

Computing $\OPTon$ directly via Proposition~\ref{prop:bellman} inspects
exponentially many subsets. Our constructive proof bypasses this recursion by
working with offline selection probabilities and independent arrival labels.
Table~\ref{tab:roadmap} summarizes how the sections and appendices fit
together to prove Theorems~\ref{thm:main}--\ref{thm:two}.

\begin{table}[!htb]
\centering
\small
\renewcommand{\arraystretch}{1.15}
\begin{tabular}{@{}l >{\raggedright\arraybackslash}p{4.3cm} >{\raggedright\arraybackslash}p{7.9cm}@{}}
\toprule
Section & Key results established & Role in the paper \\
\midrule
Section~\ref{sec:labels}
  & Lemmas~\ref{lem:labels}, \ref{lem:load-move}
  & Threshold blocks, independent arrival labels, one-block stability \\
Section~\ref{list}
  & Lemmas~\ref{lem:key-props}, \ref{lem:weighted}, \ref{lem:load-shift};
    Proposition~\ref{prop:run}
  & Rational priority, $O(n^3\log(n+1))$ updates, proof of Theorem~\ref{thm:transfer} \\
Section~\ref{sec:cost}
  & Lemmas~\ref{lem:common}, \ref{lem:tangent}, \ref{lem:crossing};
    Proposition~\ref{prop:scalar}
  & Common-quantile coupling, tangent priority, scalar reduction \\
Section~\ref{sec:grid}
  & Proposition~\ref{prop:grid}
  & Grid/rank reduction, completion of Lemma~\ref{lem:weighted} \\
Section~\ref{sec:compute}
  & Propositions~\ref{prop:derand}, \ref{prop:confluence}
  & Derandomization, bit bounds (Theorem~\ref{thm:time}), acceleration \\
Section~\ref{end}
  & Propositions~\ref{prop:iid-limit}, \ref{prop:max-law}
  & Sharpness, convergence rate (Theorem~\ref{thm:finite}), $n=2$ (Theorem~\ref{thm:two}) \\
Section~\ref{sec:oracle}
  & Proposition~\ref{prop:rat-hard}
  & Finite-query bound (Theorem~\ref{thm:oracle}), completion of Theorem~\ref{thm:main} \\
Appendices~\ref{app:cert}--\ref{app:lean}
  & Integer certificates \& Lean~4 scope
  & Complete verification specifications and reproduction commands \\
\bottomrule
\end{tabular}
\caption{Roadmap of the paper's results and proof structure.}\label{tab:roadmap}
\end{table}
\FloatBarrier

\section{Independent arrival labels and their loads}\label{sec:labels}

As noted after Theorem~\ref{thm:transfer}, applying it to the offline maximum
rule $\tauoff=\min\arg\max_{j\in[n]} X_j$ (with $b_i(x)$ given
by~\eqref{eq:bi-max}) yields $\E[X_{\pi(\tauon)}]=G\,\OPToff$, and
Proposition~\ref{prop:bellman} upgrades $(\pi,\tauon)$ to a deterministic
threshold strategy $(\pi',\boldsymbol\theta)$. When $n=1$, accepting $X_1$
with probability $G b_1(X_1)$ proves Theorem~\ref{thm:transfer} directly. We
therefore assume $n\ge 2$ throughout Sections~\ref{sec:labels}--\ref{sec:grid}.

\subsection{From offline selection probabilities to threshold blocks}

Fix an offline selection rule $\tauoff\in[n]\cup\{\infty\}$. For each $i\in[n]$,
$x\ge 0$, and $y\in[0,1]$, define its conditional selection probability and
threshold acceptance probability by
\[
 b_i(x)=\PP(\tauoff=i\mid X_i=x),\qquad
 q_i(y)=\PP\bigl(b_i(X_i)>1-y\bigr).
\]
As $y$ increases from $0$ to $1$, the event $\{b_i(X_i)>1-y\}$ expands, so
$q_i(y)$ is nondecreasing and left-continuous in $y$, with
\[
 T=\sum_{i=1}^n\int_0^1 q_i(y)\dd y=\sum_{i=1}^n \E\bigl[b_i(X_i)\bigr]=\PP(\tauoff\in[n])\le 1.
\]
Partition $[0,1]$ into $N=24000n$ equal blocks $[(k-1)/N,k/N]$ ($k\in[N]$,
Figure~\ref{fig:blocks}). For block $(i,k)$, define its right-endpoint
acceptance probability $q^+_{ik}$ (used to key block $(i,k)$ in
Section~\ref{list}), offline mass $p_{ik}$, and block-averaged acceptance
probability $\alpha_{ik}(x)$ by
\[
 q^+_{ik}=\lim_{y\uparrow k/N} q_i(y)=q_i(k/N),\qquad
 p_{ik}=\int_{(k-1)/N}^{k/N} q_i(y)\dd y,\qquad
 \alpha_{ik}(x)=[Nb_i(x)+k-N]_0^1,
\]
where $[\,\cdot\,]_0^1$ clips to $[0,1]$. Direct integration gives
\begin{equation}\label{eq:alpha-ids}
 \sum_{k=1}^N \alpha_{ik}(x)=Nb_i(x),\qquad
 \E\bigl[\alpha_{ik}(X_i)\bigr]=\int_0^1\PP\bigl(b_i(X_i)>1-\tfrac{k-1+u}{N}\bigr)\dd u=Np_{ik}.
\end{equation}

Consider any global schedule (ordered list) of all $nN$ blocks $(i,k)$ that
preserves each item's internal order $(i,1)\prec\cdots\prec(i,N)$. For a target
ratio $z\in(0,1)$, set $w_z(t)=z/(1-zt)$ for $t\in[0,1]$. As we scan the
schedule from start to finish, we track the cumulative offline mass $t$
processed so far and per-item survival factors $\sigma_i$ whose product stays
equal to $1-zt=\prod_{j=1}^n\sigma_j$ (when the schedule is feasible, $\sigma_i$
equals the uncoupled probability that item $i$ has not yet qualified at an
earlier block, as verified in Lemma~\ref{lem:labels}). Formally, initialize
$t=0$ and $\sigma_i=1$ ($i\in[n]$), and update at each block $(i,k)$ by
\begin{equation}\label{updates}
 \lambda_{ik}=\frac{\sigma_i w_z(t)}{N},\qquad
 \sigma_i\gets\sigma_i\bigl(1-w_z(t)p_{ik}\bigr),\qquad
 t\gets t+p_{ik}.
\end{equation}
Define the \emph{load} of item $i$ at $z$ by
\[
 L_i(z)=\sum_{k=1}^N\lambda_{ik},
\]
and call the schedule \emph{feasible at $z$} if $L_i(z)\le 1$ for every
$i\in[n]$.

\begin{lemma}[Exact implementation by independent arrival labels]\label{lem:labels}
For any $z\in(0,1)$, every schedule feasible at $z$ induces an admissible
online strategy $(\pi,\tauon)$ (via independent arrival labels) satisfying
\[
 \PP\bigl(\pi(\tauon)=i\mid X_i=x\bigr)=z\,b_i(x)
 \qquad\text{for $F_i$-almost every $x$ and every } i\in[n].
\]
\end{lemma}
\begin{proof}
Along the scan, $t+p_{ik}\le T\le 1$ and $z\in(0,1)$, so $1-zt>0$ and
$1-w_z(t)p_{ik}=(1-z(t+p_{ik}))/(1-zt)>0$; by induction, $\sigma_i>0$ and
$\lambda_{ik}\ge 0$ at every block. Since $L_i(z)=\sum_{k=1}^N\lambda_{ik}\le 1$,
draw independent arrival labels $\kappa_i\in[N]\cup\{\infty\}$ with
$\PP(\kappa_i=k)=\lambda_{ik}$ ($k\in[N]$) and $\PP(\kappa_i=\infty)=1-L_i(z)$,
together with independent acceptance coins $U_i\sim\mathrm{Unif}[0,1]$ (all
absorbed into the independent seed $\xi$). Because distinct items occupy
distinct blocks in the schedule, no ties arise among items with
$\kappa_i<\infty$. Let $\pi$ inspect all items with $\kappa_i<\infty$ in the
schedule order of their blocks $(i,\kappa_i)$, appending skipped items
($\kappa_i=\infty$) at the end; when $X_i$ is reached at $(i,k)$, accept it iff
$U_i\le\alpha_{ik}(X_i)$ (and reject skipped items).

For each block $(i,k)$, let $Q_{ik}=\{\kappa_i=k,\;U_i\le\alpha_{ik}(X_i)\}$
be the per-item \emph{qualification} event (item $i$ would be accepted if
reached at $(i,k)$), and write $t_{ik}$ and $\sigma_{j,ik}$ for the values of
$t$ and $\sigma_j$ immediately before block $(i,k)$ is scanned. We verify by
induction along the schedule that at every position $\sigma_i$ equals the
probability that item $i$ has not qualified at any earlier block and
$\prod_{j=1}^n\sigma_j=1-zt$. Both hold initially at $t=0$ with $\sigma_j=1$.
At block $(i,k)$, by~\eqref{eq:alpha-ids},
\[
 \PP(Q_{ik})=\lambda_{ik}\,\E\bigl[\alpha_{ik}(X_i)\bigr]
 =\lambda_{ik}\cdot Np_{ik}=\sigma_{i,ik} w_z(t_{ik})p_{ik}.
\]
Because the events $Q_{i,1},\ldots,Q_{i,N}$ are pairwise disjoint for fixed
$i$, subtracting $\PP(Q_{ik})$ updates item $i$'s non-qualification probability
to $\sigma_{i,ik}(1-w_z(t_{ik})p_{ik})$, multiplying $\prod_{j=1}^n\sigma_j$ by
\[
 1-w_z(t_{ik})p_{ik}=\frac{1-z(t_{ik}+p_{ik})}{1-zt_{ik}}
\]
and preserving $\prod_{j=1}^n\sigma_j=1-zt$.

Now fix item $i$ and condition on $X_i=x$. Conditional on $\kappa_i=k$, item
$i$ cannot qualify before $(i,k)$, so no other item is accepted before $(i,k)$
if and only if no rival $j\ne i$ qualifies at any block preceding $(i,k)$. By
independence across items, this event has probability
$\prod_{j\ne i}\sigma_{j,ik}=(1-zt_{ik})/\sigma_{i,ik}$, giving
\[
 \lambda_{ik}\prod_{j\ne i}\sigma_{j,ik}
 =\frac{\sigma_{i,ik} w_z(t_{ik})}{N}\cdot\frac{1-zt_{ik}}{\sigma_{i,ik}}
 =\frac{z}{N}.
\]
Summing over $k\in[N]$ and applying~\eqref{eq:alpha-ids} yields
\[
 \PP\bigl(\pi(\tauon)=i\mid X_i=x\bigr)
 =\sum_{k=1}^N \lambda_{ik}\Bigl(\prod_{j\ne i}\sigma_{j,ik}\Bigr)\alpha_{ik}(x)
 =\sum_{k=1}^N \frac{z}{N}\alpha_{ik}(x)=z\,b_i(x).\qedhere
\]
\end{proof}

\subsection{Continuous load representation and one-block stability}

To analyze how loads respond when blocks are reordered, it is convenient to
trace the schedule continuously by advancing item $i$'s threshold coordinate
$y_i$ through each of its blocks at unit rate while holding the other items'
coordinates fixed. Along this continuous path, set
\begin{equation}\label{path}
 B_i=\int_0^{y_i}q_i(y)\dd y,\qquad t=\sum_{j=1}^n B_j,\qquad
 \sigma_i=\exp\!\left(-\int w_z\dd B_i\right),\qquad
 L_i(z)=\int_0^1\sigma_i w_z\dd y_i,
\end{equation}
where the exponent in $\sigma_i$ integrates over the prefix of the path up to
the current point. For each item $j\in[n]$, write $W_j(y)$ (defined for almost
every $y\in[0,1]$, taking values on the open block interiors $((k-1)/N,k/N)$)
for the value of $w_z$ when item $j$'s coordinate reaches $y$. Fixing an item
$i$, abbreviate $W=W_i$ and $q=q_i$, and define the measure
$M(\dd v)=\dd v/v^2+\delta_1(\dd v)$ on $(0,1]$, where $\delta_1$ denotes the
Dirac point mass at $1$.

\begin{lemma}[Continuous load formula and one-block stability]\label{lem:load-move}
The continuous path~\eqref{path} agrees with the discrete recursion~\eqref{updates},
and each item's load admits the representation
\begin{equation}\label{load}
 L_i(z)=\int_{\{q=0\}}W\dd y+\int_{(0,1]}\bigl(1-e^{-D(v)}\bigr)\,M(\dd v),
 \qquad D(v)=\int_{\{q\le v\}}Wq\dd y.
\end{equation}
Consequently:
\begin{enumerate}[label=(\roman*),leftmargin=*,itemsep=2pt,topsep=4pt]
\item Viewing $L_i$ as a functional of $W$, if two nonnegative integrable
profiles satisfy $W\le \widetilde W$ pointwise then
$L_i(W)\le L_i(\widetilde W)$, and in general
$|L_i(W)-L_i(\widetilde W)|\le\|W-\widetilde W\|_{L^1([0,1])}$.
\item Moving a single block $(i,k)$ earlier without altering any item's
internal order yields new loads satisfying $L'_i(z)\le L_i(z)$ and
$L'_j(z)\ge L_j(z)$ for every $j\ne i$.
\item Under the same move, for every $G\in[\Gamma^\star+0.00125/n,\,\Gamma^\star+0.0012501/n]$,
$L'_i(G)\ge L_i(G)-3/N$.
\end{enumerate}
\end{lemma}
\begin{proof}
Outside item $i$'s blocks, $B_i$ is constant, so $\sigma_i$ is constant. Inside
any block $(i,k)$ of item $i$, only $y_i$ advances, so $\dd t=\dd B_i$. Since
$w_z'=w_z^2$, we have $\dd(\sigma_i w_z)=\sigma_i(w_z'-w_z^2)\dd t=0$. Hence
$\sigma_i w_z$ is constant across block $(i,k)$, which also implies that
$\sigma_i$ is multiplied across $(i,k)$ by
$w_z(t)/w_z(t+p_{ik})=1-w_z(t)p_{ik}$; thus the continuous
formulas~\eqref{path} agree exactly with the discrete recursion~\eqref{updates}.

To establish~\eqref{load}, note that $M([q,1])=\int_q^1 v^{-2}\dd v+1=1/q$ for
every $q\in(0,1]$. Because $-\dd\sigma_i=\sigma_i Wq\dd y$ and $q$ is
nondecreasing, integrating over the prefix $\{q\le v\}$ gives
$1-e^{-D(v)}=\int_{\{q\le v\}}\sigma_i Wq\dd y$. Integrating against $M(\dd v)$
and applying Tonelli's theorem yields
\[
 \int_{(0,1]}\bigl(1-e^{-D(v)}\bigr)\,M(\dd v)
 =\int_{\{q>0\}}\sigma_i Wq\cdot M([q,1])\dd y
 =\int_{\{q>0\}}\sigma_i W\dd y.
\]
Since $\sigma_i=1$ on $\{q=0\}$, adding $\int_{\{q=0\}}W\dd y$ proves~\eqref{load}.

For part~(i), nonnegativity of $W,\widetilde W$ ensures $D(v)\ge 0$, and the
map $D\mapsto 1-e^{-D}$ is nondecreasing and $1$-Lipschitz on $[0,\infty)$.
Comparing $W$ and $\widetilde W$ therefore gives
\[
 |L_i(W)-L_i(\widetilde W)|
 \le\int_{\{q=0\}}|W-\widetilde W|\dd y
 +\int_{(0,1]}\left(\int_{\{q\le v\}}|W-\widetilde W|\,q\dd y\right)M(\dd v)
 =\|W-\widetilde W\|_{L^1([0,1])},
\]
again using $M([q,1])=1/q$ on $\{q>0\}$.

For parts~(ii) and~(iii), moving a single block $(i,k)$ earlier without
changing any item's internal order weakly increases the cumulative mass $t$
seen by every block of every other item $j\ne i$, while weakly decreasing $t$
on the moved block $(i,k)$ and leaving $t$ unchanged on all other blocks of
item $i$. Because $w_z$ is increasing, $W'_j\ge W_j$ pointwise for every
$j\ne i$ and $W'_i\le W_i$ pointwise, so part~(i) yields $L'_j(z)\ge L_j(z)$
and $L'_i(z)\le L_i(z)$. Moreover, $W'_i$ differs from $W_i$ only on the moved
block of length $1/N$; since $G<0.75$ implies $w_G(1)=G/(1-G)<3$, we have
$\|W_i-W'_i\|_{L^1([0,1])}\le 3/N$, and part~(i) gives
$L'_i(G)\ge L_i(G)-3/N$.
\end{proof}

\section{Finding a feasible schedule}\label{list}

By Lemma~\ref{lem:labels}, proving Theorem~\ref{thm:transfer} reduces to
constructing a global schedule satisfying $L_i(G)\le 1$ for all $i\in[n]$ at
any target ratio $G\in[\Gamma^\star+0.00125/n,\,\Gamma^\star+0.0012501/n]$.
Recall $N=24000n$ and set
\[
 b=\frac{1}{2},\qquad \beta=\frac{9}{4},\qquad \gamma(a)=1+ba,\qquad \rho=\frac{1}{N}.
\]
(As shown in Section~\ref{sec:cost}, these parameters and the priority
rule~\eqref{key} arise directly from linearizing~\eqref{load} with a supporting
tangent line.) For a weight $a\in(0,1]$ and acceptance probability $q\in[0,1]$,
set $u=q/(q+\beta a)$ and define the waiting-cost factor $Y_a(q)$ and rational
priority key $r_a(q)$ by
\begin{equation}\label{key}
 Y_a(q)=\gamma(a)-a\beta u=1+\frac{a}{2}-\frac{9aq}{9a+4q},\qquad
 r_a(q)=\frac{q}{aY_a(q)}.
\end{equation}
Given a weight $a_{ik}\in(0,1]$ for each block $(i,k)$, we sort all $nN$
blocks by increasing key $r_{a_{ik}}(q^+_{ik})$, breaking ties
deterministically by item index and then block index. The next lemma records the monotonicity and scaling properties
of $r_a(q)$ needed for our adjustment loop and error analysis.

\begin{lemma}[Monotonicity and scaling of the rational priority]\label{lem:key-props}
For each fixed $a\in(0,1]$, the key $r_a(q)$ satisfies $r_a(0)=0$ and is
strictly increasing in $q\in[0,1]$, with $Y_a(q)\ge 1-q/3>0$. Moreover, for
every fixed $q\in[0,1]$ and weights $0<a\le c\le 1$,
\begin{equation}\label{drift}
 r_c(q)\le r_a(q)\le (c/a)^2 r_c(q).
\end{equation}
\end{lemma}
\begin{proof}
Since $u=q/(q+\beta a)$ increases with $q$, the factor $Y_a(q)$ decreases in
$q$. By AM--GM, $aq\le\sqrt{2/3}\,(9a^2/8+q^2/3)\le 9a^2/8+q^2/3$ for all $q\ge 0$,
which rearranges to $9aq/(9a+4q)\le a/2+q/3$ and hence $Y_a(q)\ge 1-q/3$ for
all $q\ge 0$ (in particular, $Y_a(q)>0$ on $[0,1]$). Thus
$r_a(q)=q/(aY_a(q))$ vanishes at $q=0$ and increases strictly in $q$.

For fixed $q\in[0,1]$, differentiating $aY_a(q)=a+a^2/2-a^2\beta u$ with
respect to $a$ gives
\[
 \partial_a(aY_a)=1+a-\beta a u(1+u)\ge a+(1+\beta a)^{-2}>0,
\]
using $u\le(1+\beta a)^{-1}$ so that
$1-\beta a u(1+u)\ge 1-\beta a(1+\beta a)^{-1}(1+(1+\beta a)^{-1})=(1+\beta a)^{-2}$.
Rewriting $\partial_a(aY_a)=Y_a+a/2-\beta a u^2$ then yields
\[
 \partial_{\log a}\log(aY_a)
 =\frac{a\,\partial_a(aY_a)}{aY_a}
 =1+\frac{a/2-\beta a u^2}{Y_a}
 \le 1+\frac{a}{2Y_a}<2,
\]
since $Y_a(q)\ge 1-q/3\ge 2/3$ implies $a/(2Y_a)\le 3/4<1$ for $a\le 1$.
Integrating $0<\partial_{\log a}\log(aY_a)<2$ from $a$ to $c$ gives
$aY_a(q)\le cY_c(q)\le (c/a)^2 aY_a(q)$, which is~\eqref{drift}.
\end{proof}

Our main analytic estimate bounds a weighted average of the load deviations
$L_i(\Gamma^\star)-1$ whenever each item's block weights stay within a factor
$1+\rho$ of a base weight vector on the simplex.

\begin{lemma}[Weighted load inequality]\label{lem:weighted}
Let $a_1,\ldots,a_n>0$ satisfy $\sum_{i=1}^n a_i=1$, and set
$S=\sum_{i=1}^n a_i^2$. Assign each block of item $i$ any weight in
$[a_i,(1+\rho)a_i]\cap(0,1]$ so that sorting by~\eqref{key} preserves each
item's internal block order. Then
\begin{equation}\label{weighted}
 \sum_{i=1}^n a_i\gamma(a_i)\bigl(L_i(\Gamma^\star)-1\bigr)
 \le -0.005\,S+(1+bS)\frac{9}{N}.
\end{equation}
\end{lemma}

We defer the proof of Lemma~\ref{lem:weighted} to Sections~\ref{sec:cost}
and~\ref{sec:grid}. Because $N=24000n$ and $S\ge 1/n$, after normalizing by
$\sum_{i=1}^n a_i\gamma(a_i)=1+bS$, the negative term $-0.005\,S$ yields an
average slack of at least $0.005/(n(1+b/2))=0.004/n$ for all $n\ge 2$, which
is large enough to absorb both the target shift from $\Gamma^\star$ to $G$
and the combined $12/N=0.0005/n$ discretization error.

\subsection{The adjustment algorithm}

The weights are purely auxiliary scheduling variables: they do not modify any
distribution or acceptance threshold, but only determine the global ordering
of the blocks and hence the arrival probabilities in~\eqref{updates}.

Define a nondecreasing sequence of discrete weight levels $a^{(\ell)}$ for
$\ell=hN+j\ge 0$ ($h=\lfloor\ell/N\rfloor$, $0\le j<N$) by
\[
 a^{(\ell)}=\min\bigl(1,\;\epsilon\,2^h(1+j/N)\bigr),
 \qquad \epsilon=\frac{10^{-6}}{n^2},
\]
so that $a^{(\ell+1)}\le(1+\rho)a^{(\ell)}$ and
$a^{(\ell+N)}=\min(1,2a^{(\ell)})$. Maintain an integer update counter
$m_i\in\mathbb Z_{\ge 0}$ for each item $i\in[n]$. Writing
$m_i=\ell_i N+c_i$ ($\ell_i=\lfloor m_i/N\rfloor$, $0\le c_i<N$), assign block
$(i,k)$ the weight
\begin{equation}\label{eq:block-weights}
 a_{ik}(m_i)=
 \begin{cases}
  a^{(\ell_i+1)} & (1\le k\le c_i),\\
  a^{(\ell_i)}   & (c_i<k\le N),
 \end{cases}
\end{equation}
so that item $i$'s minimum block weight is $a_i=a^{(\ell_i)}$ and every block
satisfies $a_{ik}\in[a_i,(1+\rho)a_i]\cap(0,1]$. The adjustment algorithm runs
as follows:
\begin{enumerate}[leftmargin=*,itemsep=3pt,topsep=4pt]
\item \textbf{Initialize.} Set $m_1=\cdots=m_n=0$ (all $nN$ blocks start at
weight $a^{(0)}=\epsilon$).
\item \textbf{Sort and scan.} Sort all $nN$ blocks by increasing priority key
$r_{a_{ik}}(q^+_{ik})$ via~\eqref{key}, and scan the schedule
via~\eqref{updates} at $z=G$ to compute every load $L_i(G)$.
\item \textbf{Update or terminate.} If $L_i(G)\le 1$ for every $i\in[n]$,
return the schedule and arrival probabilities $\lambda_{ik}$. Otherwise, pick
any overloaded item $i$ ($L_i(G)>1$), increment $m_i\gets m_i+1$, and return to
step~2.
\end{enumerate}

Incrementing $m_i$ raises the single block $(i,c_i+1)$ from $a^{(\ell_i)}$ to
$a^{(\ell_i+1)}$; since blocks $(i,1),\ldots,(i,c_i)$ already have weight
$a^{(\ell_i+1)}$ and blocks $(i,c_i+2),\ldots,(i,N)$ remain at $a^{(\ell_i)}$,
Lemma~\ref{lem:key-props} ensures that block $(i,c_i+1)$ can only move earlier
and every item's internal block order is preserved throughout. By
Lemma~\ref{lem:load-move}(ii)--(iii), every item with $m_i\ge 1$ therefore
maintains the near-saturation invariant
\begin{equation}\label{eq:near-sat}
 L_i(G)>1-\frac{3}{N}.
\end{equation}

To connect this lower bound at $G$ with Lemma~\ref{lem:weighted} at
$\Gamma^\star$, we first record an elementary comparison between loads at two
target ratios.

\begin{lemma}[Load comparison between two target ratios]\label{lem:load-shift}
For any schedule, every item $i$, and any $0<z\le G<1$,
\begin{equation}\label{eq:load-shift}
 L_i(G)-G\le \frac{G^2(1-z)}{z^2(1-G)}\bigl(L_i(z)-z\bigr).
\end{equation}
\end{lemma}
\begin{proof}
Fix a threshold level $y\in[0,1]$ of item $i$, and write $\sigma_i^{(z)}$ and
$\sigma_i^{(G)}$ for the survival factors~\eqref{path} at target ratios $z$
and $G$, respectively. Let $\dd\nu$ equal $\dd t-\dd B_i$ (the progress
increment of all other items) along the prefix of the schedule up to item $i$'s
level $y$, and zero thereafter, so that $0\le\dd\nu\le\dd t$ on $[0,1]$.
By~\eqref{path} and $\dd\log w_z=w_z\dd t$,
\[
 \sigma_i^{(z)} w_z
 =w_z(0)\exp\!\left(\int w_z\dd t-\int w_z\dd B_i\right)
 =z\exp\!\left(\int w_z\dd\nu\right),
\]
and analogously for $\sigma_i^{(G)} w_G$.
Choose $c\in[0,1]$ such that $\int w_z\dd\nu=\int_c^1 w_z\dd t$. Since
$w_G(t)/w_z(t)=\frac{G}{z}\cdot\frac{1-zt}{1-Gt}$ is increasing in $t$ and
$0\le\dd\nu\le\dd t$, subtracting $(w_G(c)/w_z(c))$ times the matched
integrals gives
\[
 \int w_G\dd\nu-\int_c^1 w_G\dd t
 =\int_0^c \left(\frac{w_G}{w_z}-\frac{w_G(c)}{w_z(c)}\right)w_z\dd\nu
 +\int_c^1 \left(\frac{w_G}{w_z}-\frac{w_G(c)}{w_z(c)}\right)w_z(\dd\nu-\dd t)
 \le 0.
\]
Evaluating $\exp(\int_c^1 w_z\dd t)=(1-zc)/(1-z)$ therefore yields
\[
 \sigma_i^{(z)} w_z = z+\frac{z^2(1-c)}{1-z},\qquad
 \sigma_i^{(G)} w_G \le G+\frac{G^2(1-c)}{1-G}.
\]
Eliminating $1-c$ gives
$\sigma_i^{(G)} w_G - G \le \frac{G^2(1-z)}{z^2(1-G)}(\sigma_i^{(z)} w_z - z)$
pointwise in $y$, and integrating over $y\in[0,1]$ proves~\eqref{eq:load-shift}.
\end{proof}

We can now prove that every legal run of the adjustment algorithm terminates
within an explicit $O(n^3\log n)$ number of single-block updates.

\begin{proposition}[Termination and $O(n^3\log n)$ update bound]\label{prop:run}
For any choice of overloaded items at step~3, the adjustment algorithm
terminates with a schedule feasible at $G$ in a total number of single-block
updates $T_{\mathrm{upd}}$ satisfying
\begin{equation}\label{steps}
 T_{\mathrm{upd}}<nN^2 h_{\max}\le 576000000\,n^3\bigl(20+2\lceil\log_2 n\rceil\bigr)
 =O\bigl(n^3\log(n+1)\bigr),
\end{equation}
where $N=24000n$ and $h_{\max}=\lceil\log_2(10^6 n^2)\rceil$.
\end{proposition}
\begin{proof}
Initially, the sum of itemwise minimum weights is $n\epsilon=10^{-6}/n<1$. As
long as this sum remains strictly below $1$, every item's minimum-weight block
is strictly below the cap $1$, so no item has reached the weight cap $1$.

We claim that the sum of itemwise minimum weights never reaches $1$. Suppose
for contradiction that at some update it first reaches or exceeds $1$. This
occurs only when the just-updated item $i^*$ completes a full sweep of its $N$
blocks, moving its last block from $a^{(\ell)}$ to $a^{(\ell+1)}$, so all
blocks of $i^*$ now have weight $a^{(\ell+1)}$. Take the itemwise minimum
weights at that step as $a_i$, and continuously reduce only $a_{i^*}$ from
$a^{(\ell+1)}$ toward $a^{(\ell)}$ until $\sum_{i=1}^n a_i=1$. Since
$a^{(\ell+1)}\le(1+\rho)a^{(\ell)}\le(1+\rho)a_{i^*}$, every block of every
item $i$ lies in $[a_i,(1+\rho)a_i]\cap(0,1]$ and Lemma~\ref{lem:weighted}
applies.

Locally set $\kappa=\frac{G^2(1-\Gamma^\star)}{(\Gamma^\star)^2(1-G)}\ge 1$ and
$u=\frac{\Gamma^\star(1-G)}{G(1-\Gamma^\star)}$ for this proof, so that
$(1-G)/\kappa=(1-\Gamma^\star)u^2$. For every updated item $i$, combining the
near-saturation invariant~\eqref{eq:near-sat} with Lemma~\ref{lem:load-shift}
gives
\[
 1-L_i(\Gamma^\star)
 <(1-\Gamma^\star)(1-u^2)+\frac{3}{N\kappa}
 \le\frac{2(G-\Gamma^\star)}{G}+\frac{3}{N}
 <\frac{0.00336}{n}+\frac{3}{N},
\]
using $1-u^2\le 2(1-u)=2(G-\Gamma^\star)/(G(1-\Gamma^\star))$,
$G-\Gamma^\star\le 0.0012501/n$, and $G>\Gamma^\star>0.74544$. Meanwhile,
untouched items remain at weight $\epsilon$, so their total weight is at most
$n\epsilon$ and they contribute at most $(1+b)n\epsilon$ to the weighted
deficit $\sum_i a_i\gamma(a_i)(1-L_i(\Gamma^\star))$.

Combining these bounds with Lemma~\ref{lem:weighted} and using
$\sum_i a_i\gamma(a_i)=1+bS$, we obtain
\[
 0.005\,S
 \le (1+bS)\left(\frac{0.00336}{n}+\frac{3}{N}+\frac{9}{N}\right)+(1+b)n\epsilon.
\]
Divide both sides by $(1+bS)/n$. Since $S=\sum_i a_i^2\ge 1/n$ and
$S/(1+bS)$ is increasing in $S$, we have
$nS/(1+bS)\ge 1/(1+b/n)\ge 1/(1+b/2)$ for all $n\ge 2$. Substituting
$N=24000n$, $b=1/2$, and $n^2\epsilon=10^{-6}$ yields
\[
 \frac{0.005}{1+b/2}\le \frac{0.005\,nS}{1+bS}
 \le 0.00336+\frac{12}{24000}+0.0000015,
\]
that is, $0.004\le 0.0038615$, a contradiction. Thus the sum of itemwise
minimum weights remains strictly below $1$ throughout every run.

Finally, set $h_{\max}=\lceil\log_2(10^6 n^2)\rceil$. Since $m_i\ge N^2 h_{\max}$
implies $\ell_i\ge N h_{\max}$ and hence
$a^{(\ell_i)}=\min(1,\epsilon\,2^{h_{\max}})=1$, the invariant
$\sum_i a^{(\ell_i)}<1$ forces $m_i<N^2 h_{\max}$ for every $i\in[n]$. (Note
that reducing $a_{i^*}$ at the hypothetical crossing is used solely in the
contradiction argument and never alters any counter in the algorithm.)
Summing over $i\in[n]$ yields
\[
 T_{\mathrm{upd}}=\sum_{i=1}^n m_i < nN^2 h_{\max}
 \le 576000000\,n^3\bigl(20+2\lceil\log_2 n\rceil\bigr),
\]
proving~\eqref{steps}.
\end{proof}

\begin{proof}[Proof of Theorem~\ref{thm:transfer}]
For $n=1$ accept $X_1$ with probability $G b_1(X_1)$. For $n\ge 2$, apply
Proposition~\ref{prop:run} to obtain a schedule feasible at $G$, and then apply
Lemma~\ref{lem:labels} at $z=G$. The independent arrival labels determine the
entire inspection permutation before any value is observed.
\end{proof}

\section{Waiting and consumption costs of a threshold}\label{sec:cost}

Sections~\ref{sec:cost} and~\ref{sec:grid} prove the Weighted Load Inequality
(Lemma~\ref{lem:weighted}). Throughout both sections, fix base weights
$a_1,\ldots,a_n>0$ with $\sum_i a_i=1$, set
$w=w_{\Gamma^\star}(t)=\Gamma^\star/(1-\Gamma^\star t)$, and let
$m=1/K=w_{\Gamma^\star}(1)$. Write $x$ for the current priority key along the
schedule. If the total offline acceptance probability $T<1$, extend $t$ from
$T$ to $1$ while holding all item coordinates $y_i$ fixed and assigning an
arbitrary constant key $x_b$ larger than all block keys (so all $\dd w$
integrals run up to $m=w_{\Gamma^\star}(1)$, introducing only an auxiliary term
$(m-\Gamma^\star)/x_b$ that vanishes as $x_b\to\infty$). Blocks with key $0$ (since $r_a(q^+_{ik})=0$ implies $q^+_{ik}=0$ and hence
$p_{ik}=0$) occur at $t=0$ (where $w=\Gamma^\star$) and contribute nothing to
$\dd w$ integrals.

Reparametrize cumulative progress $t\in[0,1]$ by an auxiliary time variable
$s\ge 0$ via
\[
 A(s)=1-(1+s)e^{-s},\qquad A(s)=t,\qquad F=e^{-s},
\]
where $F$ denotes this auxiliary survival factor (distinct from the CDFs
$F_i$). Because $1-\Gamma^\star t=\Gamma^\star(K+f(F))$ with
$f(F)=F(1-\log F)=F(1+s)$, we have $w=1/(K+f(F))$. Integrating by parts as $s$
runs from $0$ ($F=1$, $w=\Gamma^\star$) to $\infty$ ($F=0$, $w=m$) together
with~\eqref{eq:K-def} gives
\begin{equation}\label{eq:gw-id}
 \Gamma^\star+\int_{\Gamma^\star}^m F\dd w
 =\Gamma^\star+(0-\Gamma^\star)+\int_0^1\frac{\dd F}{K+f(F)}=1.
\end{equation}

\subsection{A common comparison for all items}

To decouple the $n$ items in~\eqref{weighted}, we introduce a per-item
comparison functional whose $a_i$-weighted sum is nonpositive across the
instance. For each item $i$, define $A_i(k)$ ($k\in[0,1]$) and its penalized
supremum $G_i(R)$ ($R\ge 0$) by
\[
 A_i(k)=\int_0^1\min\bigl(q_i(y),k\bigr)\dd y,
 \qquad
 G_i(R)=\sup_{0\le k<1}\bigl(A_i(k)+e^{-R}\log(1-k)\bigr).
\]
Here $A_i(k)$ is the offline selection probability of item $i$ captured by its
top-$k$ quantile event. Given any choice of a shared parameter $R=R(x,s)$ lying
between $s$ and $x$, define the \emph{adjusted load} of item $i$ (writing
$a=a_i$ and $\gamma=\gamma(a)$) by
\[
 J_i=\gamma\bigl(L_i(\Gamma^\star)-1\bigr)+\int_{\Gamma^\star}^m\left(\frac{A(R)-t}{x}
 +\frac{B_i-G_i(R)}{ax}\right)\dd w.
\]
The following lemma couples all $n$ items through $R$, reducing the weighted
sum in~\eqref{weighted} to the sum of $a_i J_i$.

\begin{lemma}[Common-quantile coupling inequality]\label{lem:common}
For arbitrary $k_1,\ldots,k_n\in[0,1]$ and every $R\ge 0$,
\begin{equation}\label{common}
 \sum_{i=1}^n A_i(k_i)\le 1-\prod_{i=1}^n (1-k_i),\qquad
 \sum_{i=1}^n G_i(R)\le A(R).
\end{equation}
Consequently, for any choice of $R=R(x,s)$ and any auxiliary tail key $x_b$,
\begin{equation}\label{eq:Ji-sum}
 \sum_{i=1}^n a_i\gamma(a_i)\bigl(L_i(\Gamma^\star)-1\bigr)
 \le \sum_{i=1}^n a_i J_i + \frac{m-\Gamma^\star}{x_b}.
\end{equation}
\end{lemma}
\begin{proof}
Let $U_1,\ldots,U_n\sim\mathrm{Unif}[0,1]$ be independent tie-breakers
(independent of $(X,\tauoff)$), and let $E_i$ be the top-$k_i$ quantile event
of $(b_i(X_i),U_i)$ in lexicographic order, so $\PP(E_i)=k_i$ and $E_i$ is
nested with $\{b_i(X_i)>1-y\}$ for every $y\in[0,1]$, giving
$\PP(\{b_i(X_i)>1-y\}\cap E_i)=\min(q_i(y),k_i)$. Integrating over $y\in[0,1]$
yields
\[
 A_i(k_i)=\E\bigl[b_i(X_i)\mathbf 1_{E_i}\bigr]=\PP(\tauoff=i,\,E_i).
\]
Because the events $\{\tauoff=i\}$ are pairwise disjoint and $E_1,\ldots,E_n$
are mutually independent,
\[
 \sum_{i=1}^n A_i(k_i)
 =\PP\left(\bigcup_{i=1}^n\{\tauoff=i,\,E_i\}\right)
 \le \PP\left(\bigcup_{i=1}^n E_i\right)
 =1-\prod_{i=1}^n (1-k_i),
\]
proving the first inequality in~\eqref{common}. For the second, add
$e^{-R}\sum_i\log(1-k_i)$ to both sides and maximize $1-p+e^{-R}\log p$ over
$p=\prod_i(1-k_i)\in(0,1]$; the maximum occurs at $p=e^{-R}$ and equals
$1-e^{-R}-Re^{-R}=A(R)$.

Now multiply $J_i$ by $a_i$ and sum over $i$. Using $\sum_i a_i=1$,
$\sum_i B_i=\min(t,T)$, and $\sum_i G_i(R)\le A(R)$, the extra integral
contributes
\[
 \int_{\Gamma^\star}^m \frac{A(R)-t+\min(t,T)-\sum_i G_i(R)}{x}\dd w
 \ge \int_{\Gamma^\star}^m \frac{\min(t,T)-t}{x}\dd w
 \ge -\frac{m-\Gamma^\star}{x_b},
\]
since $\min(t,T)-t$ is nonzero only on the continuation interval $t\in[T,1]$
where $x=x_b$ and $0\le t-T\le 1$. Rearranging gives~\eqref{eq:Ji-sum}.
\end{proof}

\subsection{A tangent for the rational key}

Fix one item $i$ with base weight $a=a_i$ and $\gamma=\gamma(a)$. Write
$Y=Y_a$, $E=(1+\beta a)^{-1}$, and locally set $p=a\beta E/\gamma$. The load
functional~\eqref{load} is nonlinear because of the concave integrand
$D\mapsto 1-e^{-D}$. The next lemma linearizes~\eqref{load} by replacing
$1-e^{-D}$ with a supporting tangent line $1-\eta+\eta\log\eta+\eta D$ at a
carefully chosen slope profile $\eta(v)$; it is this linearization that
produces the waiting-cost factor $Y_a(q)$ and rational priority~\eqref{key}.

\begin{lemma}[Tangent inequality]\label{lem:tangent}
For each item $i$,
\begin{equation}\label{tangent}
 \gamma L_i(\Gamma^\star)\le a\mathcal C(a)+\int_0^1 W(y)Y\bigl(q_i(y)\bigr)\dd y,
\end{equation}
where the normalized tangent cost is
\begin{equation}\label{cost}
 \mathcal C(a)=\frac{\beta E^3}{\gamma}\sum_{j\ge 0}
 \frac{(pE)^j}{(j+1)(j+2)(2j+3)}
 +\frac{a\beta^2 E^2}{\gamma}\sum_{j\ge 0}\frac{p^j}{(j+1)(j+2)}.
\end{equation}
\end{lemma}
\begin{proof}
In the load representation~\eqref{load}, apply the elementary tangent
inequality $1-e^{-D}\le 1-\eta+\eta\log\eta+\eta D$ at the slope profile
$\eta(v)$ defined by
\[
 \gamma\eta(v)=Y(v)-vY'(v)=\gamma-a\beta\left(\frac{v}{v+\beta a}\right)^2
 \quad (0<v<1),\qquad \gamma\eta(1)=Y(1).
\]
Differentiating $Y(v)/v$ shows that $-(Y(v)/v)'=\gamma\eta(v)/v^2$, so
$q\int_{[q,1]}\gamma\eta\dd M=Y(q)$ for every $q\in(0,1]$, while
$Y(0)=\gamma$. Integrating the linear term $\eta D$ against $\gamma M(\dd v)$
therefore gives $\int_0^1 W(y)Y(q_i(y))\dd y$.

For the constant term, put
$\psi(z)=z+(1-z)\log(1-z)=\sum_{j\ge 0} z^{j+2}/((j+1)(j+2))$. Substituting
$u=v/(v+\beta a)$ (so $\dd v/v^2=\dd u/(a\beta u^2)$ and $v\in(0,1)$ maps to
$u\in(0,E)$) yields
\[
 \gamma\int_{(0,1]}\psi(1-\eta)\dd M
 =\gamma\left(\int_0^E\psi\!\left(\frac{a\beta u^2}{\gamma}\right)\frac{\dd u}{a\beta u^2}+\psi(p)\right)
 =a\mathcal C(a),
\]
matching~\eqref{cost} term by term.
\end{proof}

\begin{figure}[H]
\centering
\begin{tikzpicture}[scale=1.02,>=Stealth]
  % Axes
  \draw[->,thick] (0,0) -- (7.6,0) node[right] {\small global priority key $x$};
  \draw[->,thick] (0,0) -- (0,3.8) node[above] {\small marginal cost per $\dd w$};

  % Parameters: Y_a(q) = 1.65, q/(a x) = 5.4 / x => intersection at x = 5.4/1.65 = 3.27
  % Shaded lower envelope
  \fill[black!8] (0,0) -- (0,1.65) -- (3.27,1.65)
    -- plot[domain=3.27:7.2,samples=40] (\x,{5.4/\x}) -- (7.2,0) -- cycle;

  % Waiting cost line
  \draw[thick,dashed,black!65] (3.27,1.65) -- (7.2,1.65)
    node[right,black] {\small $Y_a(q)$ (waiting)};

  % Consumption cost curve
  \draw[thick,dashed,black!65,domain=1.55:3.27,samples=30] plot (\x,{5.4/\x});
  \node[above right] at (1.76,3.30) {\small $q/(ax)$ (consumption)};

  % Active lower envelope (realized cost when sorted by r_a(q))
  \draw[very thick,blue!65!black] (0,1.65) -- (3.27,1.65);
  \draw[very thick,blue!65!black,domain=3.27:7.2,samples=50] plot (\x,{5.4/\x});

  % Intersection point
  \fill[blue!65!black] (3.27,1.65) circle (2.2pt);
  \draw[dotted,thick] (3.27,0) -- (3.27,1.65);
  \node[below] at (3.27,-0.08) {\small $r_a(q)=\dfrac{q}{aY_a(q)}$};

  % Region annotations
  \node[align=center,font=\footnotesize,blue!65!black] at (1.6,0.95)
    {unprocessed\\pays $Y_a(q)$};
  \node[align=center,font=\footnotesize,blue!65!black] at (5.45,0.42)
    {processed\\pays $q/(ax)$};

  % Weight-increase shift arrow (placed cleanly to the right of the dashed curve)
  \draw[->,thick,red!65!black] (4.95,2.42) -- (3.38,2.42);
  \node[above,font=\footnotesize,red!65!black] at (4.55,2.46)
    {raising weight $a$ shifts $r_a(q)$ left};
\end{tikzpicture}
\caption{Crossing of the waiting cost $Y_a(q)$ and the consumption cost
$q/(ax)$ for a fixed threshold level of acceptance probability $q$. Sorting
blocks by $r_a(q)=q/(aY_a(q))$ follows the lower envelope
$\min\{Y_a(q),q/(ax)\}$ (solid curve), up to an $O(1/N)$ boundary error per
item (Lemma~\ref{lem:crossing}). Raising an item's weight $a$ decreases
$r_a(q)$ by~\eqref{drift}, moving its threshold blocks earlier in the
schedule.}\label{fig:crossing}
\end{figure}
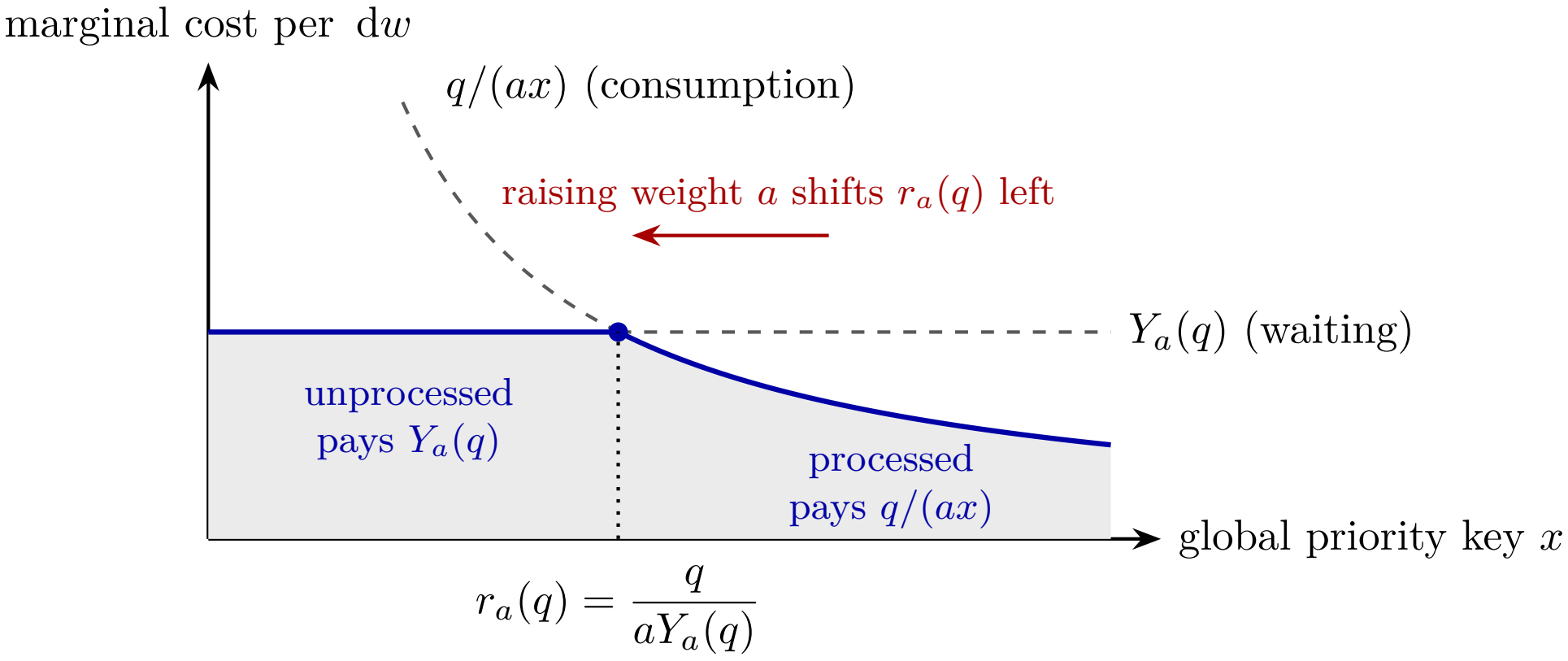

We now combine Lemma~\ref{lem:tangent} with the $B_i/(ax)$ term in $J_i$.
Using $W(y)=\Gamma^\star+\int_{\Gamma^\star}^{W(y)}\dd w$ and
$B_i=\int_0^1 q_i(y)\mathbf 1_{\{W(y)<w\}}\dd y$ (as $W(y)$ is strictly
increasing wherever $q_i(y)>0$), Tonelli's theorem gives the exact
waiting/consumption decomposition
\[
\begin{aligned}
 \int_0^1 W(y)Y\bigl(q_i(y)\bigr)\dd y+\int_{\Gamma^\star}^m \frac{B_i}{ax}\dd w
 ={}&\int_0^1 \Gamma^\star Y\bigl(q_i(y)\bigr)\dd y\\
 &+\int_0^1\int_{\Gamma^\star}^m\left(Y\bigl(q_i(y)\bigr)\mathbf 1_{\{w<W(y)\}}
   +\frac{q_i(y)}{ax}\mathbf 1_{\{w>W(y)\}}\right)\dd w\dd y.
\end{aligned}
\]
Thus each threshold level $y$ with $q=q_i(y)$ pays \emph{waiting cost} $Y(q)$
per unit $\dd w$ before it is processed ($w<W(y)$) and \emph{consumption cost}
$q/(ax)$ per unit $\dd w$ afterward ($w>W(y)$). These two rates cross at
$x=r_a(q)$ (Figure~\ref{fig:crossing}), and sorting by $r_a(q)$ realizes the
lower envelope $\min\{Y(q),\,q/(ax)\}$ up to error $9\gamma/N$.

\begin{lemma}[Two-cost crossing bound]\label{lem:crossing}
Under the assumptions of Lemma~\ref{lem:weighted}, for every item $i$,
\begin{equation}\label{eq:crossing}
\begin{aligned}
 \int_0^1 W(y)Y\bigl(q_i(y)\bigr)\dd y
 +\int_{\Gamma^\star}^m \frac{B_i}{ax}\dd w
 \le{}&\frac{9\gamma}{N}
 +\int_0^1 \Gamma^\star Y\bigl(q_i(y)\bigr)\dd y\\
 &+\int_0^1\int_{\Gamma^\star}^m\min\left\{Y\bigl(q_i(y)\bigr),\frac{q_i(y)}{ax}\right\}\dd w\dd y.
\end{aligned}
\end{equation}
\end{lemma}
\begin{proof}
At any point along the schedule with current key $x$, compare the actual rate
paid at threshold level $y$ of item $i$ with $\min\{Y(q),\,q/(ax)\}$, where
$q=q_i(y)$:
\begin{itemize}[leftmargin=*,itemsep=2pt,topsep=4pt]
\item \emph{Processed threshold levels.} If level $y$ has already been
processed, it belongs to a block $(i,k)$ whose actual weight is at most
$(1+\rho)a$ and whose actual key is at most $x$, with $q=q_i(y)\le q^+_{ik}$
almost everywhere on block $(i,k)$. By Lemma~\ref{lem:key-props},
$r_a(q)\le r_a(q^+_{ik})\le (1+\rho)^2 x$, so $q/(ax)\le (1+\rho)^2 Y(q)$.
Thus the excess of $q/(ax)$ over $\min\{Y(q),\,q/(ax)\}$ is at most
$((1+\rho)^2-1)Y(q)\le 3\rho\gamma$.
\item \emph{Unprocessed threshold levels.} Exempt only the unprocessed
remainder of item $i$'s earliest unfinished block (the entire block if it has
not yet started), whose length in $y$ is at most $1/N$ and whose waiting cost
is at most $\gamma$, contributing at most $\gamma/N$ per unit $\dd w$. Every
subsequent unprocessed level of item $i$ has $q$ at least that block's $q^+$
almost everywhere; since that block's actual key is at least $x$ and its
weight is at least $a$, \eqref{drift} gives $r_a(q)\ge x$, i.e.,
$Y(q)\le q/(ax)$, so non-exempt unprocessed levels incur zero extra cost (ties
cause no problem).
\end{itemize}
Summing the two contributions gives at most $4\gamma/N$ per unit $\dd w$.
Integrating over $w\in[\Gamma^\star,m]$ and using
$m-\Gamma^\star=\Gamma^\star/(1-\Gamma^\star)-\Gamma^\star<2.2$ (since
$0.745<\Gamma^\star<0.7455$, hence $m<2.93$) yields an error of at most
$4(2.2)\gamma/N<9\gamma/N$, establishing~\eqref{eq:crossing}.
\end{proof}

\subsection{Reduction to a one-item scalar inequality}

We now incorporate the remaining coupling terms $(A(R)-t)/x-G_i(R)/(ax)$ in
$J_i$ and decouple the problem completely into a one-item scalar inequality.
Introduce a nonnegative auxiliary function $\phi=F\,v(a,s)$ (to be chosen in
Section~\ref{sec:grid}) that serves as a dual offset against the survival
factor $F$, and locally set $\tilde u=e^{-R}$ and
\[
 d=a\bigl(x\phi-A(R)+t\bigr),\qquad V_0=\frac{d}{ax\tilde u},\qquad z=\min(R,d/\tilde u),
 \qquad k=1-e^{-z},\qquad H=\frac{k+d-\tilde u z}{ax}.
\]
We will ensure $V_0\ge 0$ everywhere (note $d\ge \tilde u z$ immediately from
$z\le d/\tilde u$). Direct minimization over $y\in[0,R]$ gives the equivalent
representation
\begin{equation}\label{HH}
 H=\min_{0\le y\le R}\left(\frac{A(y)}{ax}+e^{-y}V_0\right)
 =\frac{K_R(axV_0)}{ax},
 \qquad K_R(p)=1-e^{-\min(p,R)}+(p-R)_+e^{-R}.
\end{equation}
In particular, $K_R(p)\ge 1-e^{-p}$ for all $p\ge 0$.

\begin{proposition}[Reduction to a one-item scalar inequality]\label{prop:scalar}
Whenever $V_0\ge 0$ for all $s\ge 0$ and $x>0$, each item's adjusted load satisfies
\begin{equation}\label{scalar}
 \begin{aligned}
 J_i\le{}&\frac{9\gamma}{N}+a\mathcal C(a)-ab(1-\Gamma^\star)+\int_{\Gamma^\star}^m(\phi-F)\dd w\\
 &+\sup_{0\le q\le 1}\left\{\Gamma^\star\bigl(Y(q)-\gamma\bigr)+
 \int_{\Gamma^\star}^m\sup_{x>0}\bigl[\min\{Y(q),q/(ax)\}-H\bigr]_+\dd w\right\}.
 \end{aligned}
\end{equation}
\end{proposition}
\begin{proof}
Evaluating the supremum defining $G_i(R)$ at $k=1-e^{-z}$ gives
$G_i(R)\ge\int_0^1\min(q_i(y),k)\dd y-\tilde u z$. Since $d\ge \tilde u z$ and
$(A(R)-t)/x=\phi-d/(ax)$, we have for every $q\in[0,1]$,
\[
 \frac{A(R)-t}{x}+\frac{\tilde u z-\min(q,k)}{ax}
 =\phi-\frac{d-\tilde u z+\min(q,k)}{ax}
 \le\phi-\min\!\left\{\frac{q}{ax},\,H\right\},
\]
because $d-\tilde u z+\min(q,k)$ equals $axH$ when $q\ge k$ and is at least
$q$ when $q<k$ (using $d-\tilde u z\ge 0$). Integrating over $y\in[0,1]$ gives
\[
 \frac{A(R)-t}{x}-\frac{G_i(R)}{ax}
 \le\phi-\int_0^1\min\!\left\{\frac{q_i(y)}{ax},\,H\right\}\dd y.
\]
Combine this with Lemma~\ref{lem:tangent} and Lemma~\ref{lem:crossing}, and
rewrite $\gamma=\gamma \Gamma^\star+ab(1-\Gamma^\star)+\int_{\Gamma^\star}^m F\dd w$
using~\eqref{eq:gw-id} and $\gamma=1+ab$:
\[
\begin{aligned}
 J_i
 \le{}&\frac{9\gamma}{N}+a\mathcal C(a)-ab(1-\Gamma^\star)
 +\int_{\Gamma^\star}^m(\phi-F)\dd w\\
 &+\int_0^1\left\{\Gamma^\star\bigl(Y(q_i(y))-\gamma\bigr)
 +\int_{\Gamma^\star}^m\Bigl(\min\bigl\{Y(q_i(y)),\,q_i(y)/(ax)\bigr\}-\min\bigl\{q_i(y)/(ax),\,H\bigr\}\Bigr)\dd w\right\}\dd y,
\end{aligned}
\]
where we use
$\min\{Y(q),\,q/(ax)\}-\min\{q/(ax),\,H\}\le[\min\{Y(q),\,q/(ax)\}-H]_+$
and take the supremum over $x>0$ inside the integral and over $q\in[0,1]$
outside. This yields~\eqref{scalar}.
\end{proof}

\section{A finite certificate for all weights}\label{sec:grid}

We now instantiate $\phi=Fv(a,s)$ and $R=R(x,s)$, and reduce the one-item
bound $J_i\le 9\gamma(a_i)/N-0.005a_i$ from Proposition~\ref{prop:scalar} to a
finite integer-checked inequality over $1227$ closed weight intervals covering
$[0,1]$.

On the rectangle $0\le s\le 20$, $0<x\le 42$, we use the rectangular grid of
time nodes $s_j$ (including the breakpoints $0.5,1,3,6,20$) and position nodes
($x$-nodes) specified in Appendix~\ref{app:cert}. At each time node $s_j$, set
\[
 L_j=\min(0.9,\;0.25+0.21s_j),\qquad v_j=\max(L_j,\;1+aP_j).
\]
Here $P_j$ is evaluated from the piecewise linear interpolant through
$(0,-5)$, $(0.5,-1.86)$, $(1,-0.99)$, $(3,0.27)$, $(6,2.56)$, held constant
for $s\ge 6$, rounded down to a multiple of $1/(100Q)$ with $Q=10^{20}$.
Interpolate $v_j$ linearly in $s$ on $[0,20]$ and set $v=1$ for $s>20$. In
each grid cell, the verification code fixes a single offset $\delta$ (independent
of $a$) so that $R=s+\delta$ lies between $s$ and $x$. Substituting
$R=s+\delta$, $\tilde u=e^{-s-\delta}$, $\phi=e^{-s}v$, and
$A(R)-t=(1+s)e^{-s}-(1+s+\delta)e^{-s-\delta}$ into $V_0=(x\phi-A(R)+t)/(x\tilde u)$
and applying~\eqref{HH} with $K_R(p)\ge 1-e^{-p}$ gives
\begin{equation}\label{rect}
 V_0=e^\delta v+\frac{\delta+(1+s)(1-e^\delta)}{x},\qquad
 H\ge H_\infty=\frac{1-e^{-axV_0}}{ax}
 =\inf_{y\ge 0}\left(\frac{A(y)}{ax}+e^{-y}V_0\right).
\end{equation}

\subsection{Tails}

Outside the rectangle $0\le s\le 20$, $0<x\le 42$, we bound the contribution
to~\eqref{scalar} analytically in two regions:
\begin{itemize}[leftmargin=*,itemsep=2pt,topsep=4pt]
\item \emph{Region $s>20$, $x\le 2(s+1)$.} Take $R=s$ (so $\delta=0$ and
$v=1$). Then $V_0=1$ and
$H\ge H_\infty=(1-e^{-ax})/(ax)\ge 1-ax$ (via $1-e^{-p}\ge p-p^2$), so the
positive part in~\eqref{scalar} is at most $Y(q)-(1-ax)\le a(b+x)\le a(2s+2+b)$.
Since $\dd w=w^2 se^{-s}\dd s$ with $w\le m<3$ (so $w^2<9$) and
$\int_{20}^\infty s(2s+2+b)e^{-s}\dd s=[2(20^2+40+2)+(2+b)21]e^{-20}<937e^{-20}$,
the integral over $s>20$ is at most $9a\cdot 937 e^{-20}<a/50000$.
\item \emph{Remaining exterior region.} Here $x\ge 42$ and $x-s\ge x/2$. Take
$R=x$. Then
\[
 V_0=\frac{1+x}{x}+e^{x-s}\!\left(v-\frac{1+s}{x}\right)\ge 4x,
\]
because the bracket exceeds $0.15$ for $s\le 3$ (as $v\ge 0.25$ and
$(1+s)/x\le 4/42$) and is at least $0.38$ for $s>3$ (since $P_j\ge 0.27>0$
implies $v\ge 1$, while $(1+s)/x\le 1/42+1/2$). If $ax\le 1/2$, then using
$1-e^{-p}\ge p/(1+p)$ at $p=axV_0$ gives $H\ge 1/(ax+1/V_0)>\gamma\ge Y(q)$,
so the positive part vanishes. If $ax>1/2$, using $q\le 1$ bounds the positive
part by $e^{-axV_0}/(ax)\le 4axe^{-2x}<10^{-6}a$, which integrates over
$w\in[\Gamma^\star,m]$ to at most $(m-\Gamma^\star)\cdot 10^{-6}a<2.2\cdot 10^{-6}a$.
\end{itemize}
Together, both tail regions contribute at most $a/40000=0.000025a$ to the
integral in~\eqref{scalar}.

\subsection{Interpolating the lower bound}

Within each grid cell, $V_0$ in~\eqref{rect} is separately affine in $s$ and
$1/x$. We verify $V_0>0$ at the four vertices. On cells whose left edge is
$x=0$, the numerator $\delta+(1+s)(1-e^\delta)$ is nonnegative by concavity in
$\delta\in[-s,0]$, so checking the first positive position node suffices.

By the infimum formula in~\eqref{rect}, $H_\infty$ is separately concave in
$s$ and $1/x$. At each grid vertex, take a positive lower bound valid for
every offset $\delta$ incident to that vertex. At each time node $s_j$,
interpolate these vertex bounds linearly in $1/x$---and constantly to the left
of the first positive position node---to define $\underline H_j(x)$. The linear
interpolation of $\underline H_j(x)$ in $s$ bounds $H$ from below across the
entire rectangle. For fixed $q$ and $x$, convexity of the positive part then
allows us to interpolate upper bounds across time nodes, even when each node
$s_j$ selects its own worst $x$. Using the piecewise linear hat basis functions
$\ell_j$ on $[0,20]$ satisfying $\ell_j(s_i)=\mathbf 1_{i=j}$, define the
time-node weights
\[
 \omega_j=\int_0^{20}\ell_j\dd w,\qquad
 \tau_j=\int_0^{20} F\ell_j\dd w,\qquad
 \dd w=w^2 se^{-s}\dd s.
\]

\subsection{Reducing to ranks}

To eliminate the continuous variable $q\in[0,1]$, reparametrize by the
priority rank $r=r_a(q)>0$. Recalling $u=q/(q+\beta a)$ from
Section~\ref{list}, set $D_a(r)=\beta u$, so that $q=arY$,
$Y=1+a(b-D_a(r))$, and $\beta u=r(1-u)(\gamma-a\beta u)$. Solving this
quadratic for the smaller root yields
\begin{equation}\label{inverse}
 D_a(r)=\frac{(9/2)(4+2a)r}{l+\sqrt{l^2-36a(4+2a)r^2}},\qquad
 l=(4+11a)r+9,\qquad
 e(a)=r_a(1)=\frac{2(4+9a)}{a(8+4a+9a^2)}.
\end{equation}
At each time node $j$, define the rank envelope
\[
 U_j(r)=\inf_{0<x\le 42}\underline H_j(x)\max(1,x/r).
\]
Then the positive part at node $j$ is bounded above by $[Y-U_j(r)]_+$: for
$x\le r$ this is immediate, and for $x>r$ it follows by factoring out
$r/x<1$ from $\min\{Y,rY/x\}-\underline H_j(x)=(r/x)(Y-\underline H_j(x)x/r)$.
Ranks above $42$ may be reduced to $42$, since $U_j$ is constant for $r\ge 42$
while $Y$ is decreasing.

On a closed weight interval $[A,B]\subseteq[0,1]$ (here and below, $A$ without
an argument denotes a weight endpoint, distinct from $A(s)$), use the positive
position nodes up to $\bar e=\min(42,\lceil Q e(A)\rceil/Q)$, appending
$\bar e$ as a final rank; for $A=0$, take $\bar e=42$. At each rank node $r$,
the minimum defining $U_j(r)$ is attained at one of the position nodes or at
$x=r$, because $\underline H_j(x)$ is affine in $1/x$ and $x\underline H_j(x)$
is affine in $x$ on each interval. Between any two adjacent rank nodes
$r_-<r_+$, the function $U_j(r)$ is concave in $1/r$, being the infimum of
constants (from $x\le r_-$), multiples of $1/r$ (from $x\ge r_+$), and
$\underline H_j(r)$.

For interpolation only, extend the smaller root~\eqref{inverse} up to $\bar e$
(where the discriminant stays positive and $D_a(r)<\min(\beta,\gamma/a)$, so
$u<1$ and $Y>0$). On this range we always have $q\le 1.1$: if $r\ge e(a)$, then
$q\le r/e(a)$ (since $Y_a(q)$ is decreasing), and~\eqref{drift} together with
$e(A)\ge e(1)=26/21>2/3$ yields $\bar e/e(a)\le (1+1.5/Q)(B/A)^2<1.1$ for
$A>0$, as the intervals in Appendix~\ref{app:cert} satisfy $B/A\le 49/48$; for
$A=0$, Appendix~\ref{app:cert} uses $B=0.0005$ and $q\le 42B(1+B/2)$. By the
AM--GM bound in Lemma~\ref{lem:key-props} (valid for all $q\ge 0$),
$Y\ge 1-q/3>\beta/4$. Moreover, $r=\beta u/((1-u)(\gamma-a\beta u))$ is
increasing and convex in $u$ on this branch, so $Y$ is convex in $r$, and
using $1/(1-u)=1+rY/\beta\ge 1+r/4$ and $Y\le\gamma\le 1.5$ gives
\[
 0\le D_a'(r)=\frac{Y(1-u)^2}{1+ar(1-u)^2}\le\frac{1.5}{(1+r/4)^2}.
\]
If $1/r=\lambda/r_-+(1-\lambda)/r_+$ between adjacent rank nodes $r_-<r_+$,
the grid construction ensures
$\lambda r_-+(1-\lambda)r_+-r\le(\sqrt{r_+}-\sqrt{r_-})^2\le 10^{-4}(1+r_-/4)^2$.
Convexity and the derivative bound therefore allow interpolating $Y$ in $1/r$
with additive upper error at most $0.00015a$. Below the first positive rank
node $r_1=0.0001$, we have $U_j(r)\ge U_j(r_1)$ (as $U_j$ is nonincreasing)
and $0\le Y(r)-Y(r_1)=a(D_a(r_1)-D_a(r))\le a\cdot 1.5\,r_1=0.00015a$, so
replacing $r$ by $r_1$ incurs at most the same $0.00015a$ additive error in
$Y$. Combining the $\Gamma^\star$-term and the positive parts costs at most
$m\cdot 0.00015a<0.00045a$ extra. At $q=0$, both contributions inside the
braces of~\eqref{scalar} vanish.

\subsection{Finite inequality}

Substituting $Y=1+a(b-D_a)$ into~\eqref{scalar} and dividing by $a$ transforms
the initial term into $-\Gamma^\star D_a$ and the positive part into
$[b-D_a+(1-U_j)/a]_+$. Including both error allowances ($0.000025a$ from the
tails and $0.00045a$ from rank interpolation, summing to $0.000475a$) and
accounting for the $q=0$ case via the outer $\max(0,\cdot)$, we arrive at the
following finite verification criterion.

\begin{proposition}[Reduction to a finite grid inequality]\label{prop:grid}
Under the grid construction and vertex-positivity checks of this section,
suppose that for every $a\in(0,1]$,
\begin{equation}\label{price}
\begin{aligned}
 \mathcal C(a)-b(1-\Gamma^\star)+\sum_j \tau_j\frac{v_j-1}{a}+0.000475\\[-1pt]
 {}+\max\left(0,\;\max_{r}\left\{-\Gamma^\star D_a(r)+\sum_j\omega_j
       \left[b-D_a(r)+\frac{1-U_j(r)}{a}\right]_+\right\}\right)<-0.005,
\end{aligned}
\end{equation}
where the inner maximum runs over the finite rank grid associated with the
closed weight interval $[A,B]$ containing $a$. Then
$J_i\le 9\gamma(a_i)/N-0.005a_i$ for every item $i$, and
Lemma~\ref{lem:weighted} holds.
\end{proposition}

To verify~\eqref{price} uniformly across each closed interval $[A,B]$:
\begin{itemize}[leftmargin=*,itemsep=2pt,topsep=4pt]
\item For fixed $r$, the root $D_a(r)$ solves $D=r(1-D/\beta)(1+a(b-D))$ and
moves monotonically toward $b$ as $a$ increases, so
$D_a(r)\ge\min(D_A(r),D_B(r))$.
\item In the series~\eqref{cost} for $\mathcal C(a)$, evaluate $E$ and
$\gamma$ at $A$ and all other occurrences of $a$ (including inside
$p=a\beta E/\gamma$) at $B$. Both series arguments are checked to be at most
$1/2$, and past degree $40$ each tail at argument $z$ is bounded by $2z^{41}$.
\item For $(v_j-1)/a=\max(P_j,(L_j-1)/a)$ (which is nondecreasing in $a$ since
$L_j\le 0.9<1$), evaluate at $B$.
\end{itemize}

\subsection{Weight intervals at a vertex}

It remains to verify vertex positivity and bound $(1-U_j(r))/a$ uniformly on
each weight interval $[A,B]$, where $j$ indexes a time node $s_j$, $x$ indexes
a positive position node, $L_j$ is the piecewise floor defined at the start of
Section~\ref{sec:grid}, and $m_j$ denotes the resulting lower bound on
$U_j(r)$ at a fixed rank $r$ (distinct from $m=w_{\Gamma^\star}(1)$):
\begin{itemize}[leftmargin=*,itemsep=2pt,topsep=4pt]
\item \emph{Positive intervals ($A>0$).} Replace $v_j$ in~\eqref{rect} by
$\max(L_j,1+\min(AP_j,BP_j))$ and minimize $V_0$ over incident offsets to
obtain $V_*$. Because $xV_0=(xv-1-s)e^\delta+1+s+\delta$ is either monotone
or concave in $\delta$, checking the two extreme incident offsets suffices.
The verification checks $V_*>0$ at every vertex, sets the positive vertex
bound $M_{jx}=(1-e^{-BxV_*})/(Bx)$ (using monotonicity in $a$ for fixed
$V_*$), and computes $m_j$ from $M_{jx}$. Then
\[
 \frac{1-U_j(r)}{a}\le\max\!\left(\frac{1-m_j}{A},\,\frac{1-m_j}{B}\right)
 =\begin{cases}
   (1-m_j)/A & (m_j<1),\\
   (1-m_j)/B & (m_j\ge 1).
  \end{cases}
\]
\item \emph{First interval ($A=0$).} Here the lower floor $L_j$ in
$v_j=\max(L_j,1+aP_j)$ is inactive (since $B=0.0005$ and $L_j\le 0.9$). At
$a=0$, we have $V_0\ge 1$ because $e^{-R}+(A(R)-t)/x$ equals $F$ at $R=s$ and
decreases as $R$ moves toward $x$. Compute $V_*$ as above at $a=B$ alone and
set $v'=\min(2,V_*)$, so that $V_0\ge 1+a(v'-1)/B$. Using
$1-e^{-p}\ge p-p^2/2$ yields
\[
 H_\infty\ge 1-a d_{jx},\qquad
 d_{jx}=\frac{1-v'}{B}+\frac{x\max(1,v')^2}{2},\qquad
 M_{jx}=1-Bd_{jx}.
\]
The verification checks $V_*>0$ and $M_{jx}>0$ at every vertex; since
$1-ad_{jx}=(1-a/B)+(a/B)M_{jx}>0$ for all $a\in(0,B]$, this preserves both the
positivity of the vertex bounds and the monotonicity of $U_j$. Use $1-ad_{jx}$
as the vertex bound while computing $m_j$ at $B$ only. For any $\lambda\ge 1$,
$(1-\lambda(1-ad_{jx}))/a\le (1-\lambda M_{jx})/B$, which survives
interpolation and minimization, giving $(1-U_j)/a\le(1-m_j)/B$ regardless of
sign.
\end{itemize}

Appendix~\ref{app:cert} verifies~\eqref{price} across all $1227$ closed weight
intervals by these exact rules.

\begin{proof}[Conclusion of the proof of Lemma~\ref{lem:weighted}]
The directed integer computation in Appendix~\ref{app:cert} confirms
\eqref{price} on every closed weight interval covering $[0,1]$. By
Proposition~\ref{prop:grid}, each item satisfies
$J_i\le 9\gamma(a_i)/N-0.005a_i$. Substituting this bound into~\eqref{eq:Ji-sum}
of Lemma~\ref{lem:common} and using $\sum_i a_i\gamma(a_i)=1+bS$ gives
\[
 \sum_{i=1}^n a_i\gamma(a_i)\bigl(L_i(\Gamma^\star)-1\bigr)
 \le (1+bS)\frac{9}{N}-0.005\,S+\frac{m-\Gamma^\star}{x_b}.
\]
Because the auxiliary continuation key $x_b$ may be chosen arbitrarily large,
letting $x_b\to\infty$ proves~\eqref{weighted}.
\end{proof}

\section{A deterministic polynomial-time algorithm}\label{sec:compute}

We now convert the randomized label construction of Section~\ref{list} into a
deterministic polynomial-time algorithm for explicitly listed rational
distributions (Theorem~\ref{thm:time}). We first isolate the derandomization
step and its arithmetic operation counts.

\begin{proposition}[Derandomization and arithmetic operation count]\label{prop:derand}
Given a schedule feasible at $G$ for explicitly listed rational distributions
under the offline maximum rule~\eqref{eq:bi-max}, with $D$ total support
entries and $M=nN$ blocks, the method of conditional expectations
deterministically fixes a single arrival block (or skip) for each item without
decreasing expected reward, and Bellman threshold stopping on the resulting
permutation (with skipped items appended) attains expected reward at least
$G\,\OPToff$. In arithmetic operations, a sorted implementation uses
$O(D^2+DN)$ setup, $O(M\log(M+1))$ per pass---hence $O(n^5\log^2(n+1))$ for
the adjustment loop by~\eqref{steps}---and $O(nM)$ to fix all arrival labels.
\end{proposition}
\begin{proof}
Index the global schedule positions by $l\in[M]$. If position $l$ hosts block
$(i,k)$, set
\[
 \tilde\lambda_{il}=\lambda_{ik},\qquad
 \hat p_{il}=\E\bigl[\alpha_{ik}(X_i)\bigr]=Np_{ik},\qquad
 v_{il}=\E\bigl[X_i\,\alpha_{ik}(X_i)\bigr],
\]
and set $\tilde\lambda_{il}=\hat p_{il}=v_{il}=0$ at all positions belonging
to other items. The expected reward of the independent-label strategy is
\[
 \sum_{i=1}^n\sum_{l=1}^M \tilde\lambda_{il}v_{il}\prod_{j\ne i}
 \left(1-\sum_{r<l}\tilde\lambda_{jr}\hat p_{jr}\right),
\]
which is separately affine in each item's distribution
$(\tilde\lambda_{il})_{l=1}^M$ (with skip probability
$1-\sum_l\tilde\lambda_{il}$). Fixing each item in turn to a maximizing pure
choice (either a single arrival block or skipping) preserves or improves the
expected reward, and backward-induction Bellman thresholds on the resulting
deterministic permutation (with skipped items appended) can only improve it
further.

For the operation counts, precomputing the tie-broken
probabilities~\eqref{eq:bi-max} and block aggregates from $D$ support entries
takes $O(D^2+DN)$ operations. Each pass of the adjustment algorithm sorts and
scans $M=nN=24000n^2$ blocks in $O(M\log(M+1))$ operations; multiplying
by~\eqref{steps} gives $O(n^5\log^2(n+1))$ for the loop. To fix item $i$'s
label in one $O(M)$ pass, let
$S_{<l}^{(-i)}=\prod_{j\ne i}(1-\sum_{r<l}\tilde\lambda_{jr}\hat p_{jr})$ be
the prefix survival probability without item $i$, and let $R^{(-i)}$ and
$R_{>l}^{(-i)}$ be the total and suffix ($>l$) unconditional expected rewards
without item $i$; these prefix products and suffix sums are maintained across
$l=1,\ldots,M$ in $O(M)$ operations by tracking a count of zero factors
alongside the product of nonzero factors. Placing item $i$ deterministically
at position $l$ yields expected reward
\[
 R^{(-i)}+S_{<l}^{(-i)}v_{il}-\hat p_{il}\,R_{>l}^{(-i)},
\]
so all $O(M)$ candidate positions for item $i$ are evaluated in $O(M)$
operations, and all $n$ items in $O(nM)$ operations.
\end{proof}

\begin{proof}[Proof of Theorem~\ref{thm:time}]
The case $n=1$ is immediate; assume $n\ge 2$. Break ties for the offline
maximum by smallest index, so that
\[
 b_i(x)=\prod_{j<i}F_j(x-)\prod_{j>i}F_j(x).
\]
Given explicitly listed rational distributions, all conditional selection
probabilities $b_i(x)$ and block quantities $p_{ik},q^+_{ik}$ are rational.

To compute a rational target
$G\in[\Gamma^\star+0.00125/n,\,\Gamma^\star+0.0012501/n]$, evaluate the power
series in Appendix~\ref{app:cert} with $O(\log(n+1))$ terms and bisect on
$[0,3/4]$ to obtain an upper bound on $\Gamma^\star$ accurate to $10^{-7}/n$.
(Because the defining integral~\eqref{eq:K-def}, viewed as a function of the
trial value $z\in(0,1)$ with $K=(1-z)/z$, has derivative at least $1$, a
narrow enclosure around $1$ suffices.) Adding $0.00125/n$
to this upper estimate yields $G$. Since~\eqref{key} uses only rational
operations and each weight level has $O(\log(n+1))$ bits, every pass performs
rational sorting and updates in polynomial time.

It remains to check that all intermediate integers keep polynomial bit length
(using local parameters $Q,V_0,A,C_1,R$ in this proof, distinct from the grid
notation of Sections~\ref{sec:cost}--\ref{sec:grid}). Let $Q$ and $V_0$ be the
products of the input probability and value denominators, respectively. Write
$G=A/C_1$ and write each block's offline mass $p_{ik}$ (indexed by schedule
position $e\in[M]$) as $c_e/(NQ)$ (equivalently, its block-averaged acceptance
probability $\E[\alpha_{ik}(X_i)]=Np_{ik}$ as $c_e/Q$). Before block $e$ in a
pass, set
\[
 s_e=\sum_{d<e}c_d,
 \qquad
 Z_s=C_1 NQ-As,
 \qquad
 R=\prod_{e=1}^M Z_{s_e}\le (C_1 NQ)^M.
\]
Then the label probability is $\sigma_i AQ/Z_{s_e}$ and the survival
probability is multiplied by $Z_{s_e+c_e}/Z_{s_e}$, so an entire pass admits
the common denominator $R$. Crucially, only integer weight counters $m_i$
persist between passes, preventing denominator growth across iterations. During
derandomization (Proposition~\ref{prop:derand}), conditional values admit
common denominator $(RQ)^n V_0$, and final Bellman values admit denominator
$QV_0$.

For the series enclosure of $\Gamma^\star$, the moments in Appendix~\ref{app:cert}
through degree $h$ have common denominator $\prod_{j=0}^h (j+1)^{j+1}$.
Setting $b'=28+\lceil\log_2 n\rceil$, using $4b'$ series terms and grid
spacing $1/(4\cdot 2^{b'})$ ensures that the geometric remainder plus one grid
step is strictly below $10^{-7}/n$. All resulting integers have bit length
polynomial in the binary input size. This uniform bit-complexity bound is a
paper argument; oracle costs for general distributions require an explicit
access model (Section~\ref{sec:oracle}).
\end{proof}

\subsection{Accelerating the adjustment procedure}

Although Proposition~\ref{prop:run} bounds single-block updates in the worst
case, the counter dynamics satisfy a strong confluence property that enables
binary-search acceleration in practice.

\begin{proposition}[Least feasible counter vector and binary-search acceleration]\label{prop:confluence}
Write $L_i(G;m)$ for item $i$'s load at counter vector
$m=(m_1,\ldots,m_n)\in\mathbb Z_{\ge 0}^n$, let $e_i$ denote the $i$-th
standard basis vector, and let
$\mathcal F=\{m\in\mathbb Z_{\ge 0}^n : L_i(G;m)\le 1\ \forall i\in[n]\}$.
Every run of the adjustment procedure terminates at the unique coordinatewise
least vector $m^\star\in\mathcal F$ (i.e., $m^\star\le m'$ coordinatewise for
all $m'\in\mathcal F$). Moreover, at any counter vector $m\le m^\star$ and for
any overloaded item $i$ ($L_i(G;m)>1$), the set
$\{k\ge 0 : L_i(G;m+ke_i)>1\}$ is a finite prefix $\{0,1,\ldots,k^\star-1\}$
with $k^\star\le m^\star_i-m_i$, and replacing single-block increments by the
binary-search jump $m\mapsto m+k^\star e_i$ reaches the exact same terminal
state $m^\star$.
\end{proposition}
\begin{proof}
By Proposition~\ref{prop:run}, every legal run terminates in $\mathcal F$, so
$\mathcal F$ is nonempty. Suppose $m\le b'$ coordinatewise for some
$b'\in\mathcal F$. Any item $i$ with $L_i(G;m)>1$ must satisfy $m_i<b'_i$:
otherwise $m_i=b'_i$, and raising the remaining coordinates from $m$ to $b'$
yields $L_i(G;b')\ge L_i(G;m)>1$ by Lemma~\ref{lem:load-move}(ii),
contradicting $b'\in\mathcal F$. By induction along the run (starting from
$0\le b'$), every reachable $m$ satisfies $m\le b'$ for all $b'\in\mathcal F$,
so any terminal vector in $\mathcal F$ equals the unique least element
$m^\star$.

Now let $m\le m^\star$ and let $i$ satisfy $L_i(G;m)>1$. As $k\ge 0$
increases, raising $m_i$ alone weakly decreases $L_i(G;m+ke_i)$ by
Lemma~\ref{lem:load-move}(ii). Moreover, at $k=m^\star_i-m_i$, the vector
$m+ke_i$ agrees with $m^\star$ in coordinate $i$ and is coordinatewise at most
$m^\star$ elsewhere, so Lemma~\ref{lem:load-move}(ii) gives
$L_i(G;m+(m^\star_i-m_i)e_i)\le L_i(G;m^\star)\le 1$. Hence
$\{k\ge 0 : L_i(G;m+ke_i)>1\}$ is a finite prefix $\{0,\ldots,k^\star-1\}$
with $k^\star\le m^\star_i-m_i<N^2 h_{\max}$, which binary search locates
exactly. Because the jump $m\mapsto m+k^\star e_i$ executes $k^\star$ valid
single-block updates on an overloaded item, any sequence of such jumps
maintains $m\le m^\star$ and terminates at $m^\star$.
\end{proof}

\begin{figure}[H]\centering
\includegraphics[width=.92\linewidth]{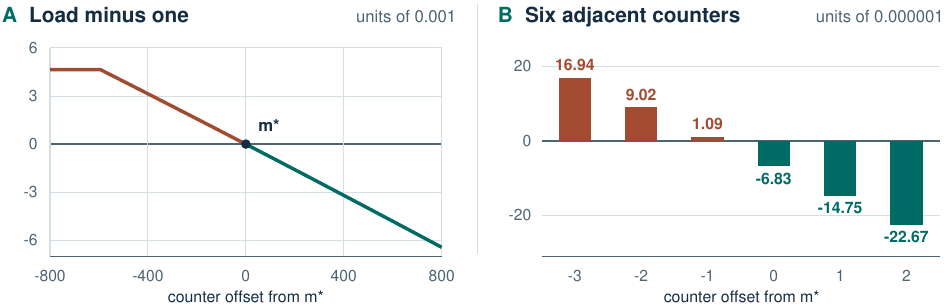}
\caption{Load deviation $L_0(G)-1$ for item $0$ at offsets from its terminal
counter $m^\star_0=740573154$ (labeled $m^*$ in the plot), with the other
counters zero. At $N=72000$, the implementation took $39$ scans. The adjacent
states were checked by exact fractions across both adjacent states ($216000$
blocks each, $432000$ total). This example gives no general scan bound.}\label{demo}
\end{figure}

Figure~\ref{demo} illustrates this acceleration on a three-item instance
(indexing the three items by $0,1,2$ to match the plot):
\[
 \begin{aligned}
  \PP(X_0=0)&=0.2,\quad \PP(X_0=2)=0.8,\\
  \PP(X_1=0)&=0.3,\quad \PP(X_1=4)=0.7,\\
  \PP(X_2=0)&=0.5,\quad \PP(X_2=1)=0.4,\quad \PP(X_2=20)=0.1.
 \end{aligned}
\]
Here the naive order $\pi_0=(0,1,2)$ earns $88/25$, whereas the algorithm
outputs $\pi=(2,1,0)$ with thresholds $\boldsymbol\theta=(82/25,8/5,0)$,
earning $619/125$ against $\OPToff=622/125$.

\section{Sharpness and \texorpdfstring{finite-$n$}{finite-n} bounds}\label{end}

We now turn to matching upper bounds, establishing asymptotic sharpness via
i.i.d.\ instances (Proposition~\ref{prop:iid-limit}), the $\Theta(1/n)$
convergence rate (Theorem~\ref{thm:finite}), the exact two-item competitive
ratios (Theorem~\ref{thm:two}), and the failure of naive i.i.d.\ reductions
that preserve the distribution of the maximum (Proposition~\ref{prop:max-law}).

\subsection{A limiting family of i.i.d.\ distributions}

Write $f(v)=v(1-\log v)$ for $0<v\le 1$ (with $f(0)=0$) and
$C=1+K=1/\Gamma^\star$. Let $u:[0,1]\to[0,1]$ solve the initial-value problem
$u(0)=0$, $u'=K+f(u)$ (so $u(1)=1$ by~\eqref{eq:K-def}), and set
\[
 u_j=u(j/n),\qquad r_j=u_{j+1}^{1/n}\qquad (0\le j<n).
\]

\begin{proposition}[Asymptotic sharpness via i.i.d.\ distributions]\label{prop:iid-limit}
There exists an explicit sequence of $n$-item i.i.d.\ instances whose optimal
competitive ratios satisfy $\OPTon_n/\OPToff_n\to \Gamma^\star$ as $n\to\infty$.
Consequently, $\inf_{n,\,F_1,\ldots,F_n} \OPTon/\OPToff\le \Gamma^\star$ over
all admissible online strategies.
\end{proposition}
\begin{proof}
Choose positive increments $y_0,\ldots,y_{n-1}$ summing to $1$ with
$y_{j+1}=r_j y_j$ for $0\le j<n-1$, and put $v_0=0$, $v_{j+1}=v_j+y_j$. Let
$Z\in[0,1]$ be a random variable whose CDF $F_Z$ equals $r_j$ on
$[v_j,v_{j+1})$, and set $h_0=y_{n-1}$. Since $r_{n-1}=1$ (so $Z\le v_{n-1}$
almost surely), the shifted Bellman operator $T(v)=h_0+\E[\max(v,Z)]$ maps
$v_{n-1}$ to $1=v_n$, and
$T(v_{j+1})-T(v_j)=\int_{v_j}^{v_{j+1}}F_Z(x)\dd x=r_j y_j=y_{j+1}$ for
$0\le j<n-1$, so backward induction from $T(v_{n-1})=1=v_n$ gives
$T(v_j)=v_{j+1}$ for all $0\le j<n$. For $n$ independent copies of $Z$, define
$\widetilde{\OPToff}_n=nh_0+\E[\max_i Z_i]=nh_0+1-\sum_{j=0}^{n-1} y_j u_{j+1}$.
Telescoping $ny_j u_j$ using $y_{j+1}=r_j y_j$ gives
\[
 C-\widetilde{\OPToff}_n=\sum_{j=0}^{n-1} y_j(K+u_{j+1}+nu_j-nr_j u_{j+1}).
\]
Each parenthesized factor equals
$K+u_{j+1}+nu_{j+1}(1-r_j)-n(u_{j+1}-u_j)$, which vanishes uniformly in $j$ as
$n\to\infty$ by the continuity of $u'=K+f(u)$ and the elementary bound
$0\le -x\log x-nx(1-x^{1/n})\le x(\log x)^2/(2n)$ for $0<x\le 1$.

To obtain a genuine i.i.d.\ distribution (without the additive shift $h_0$),
define $X$ by
\[
 X=\begin{cases}
    n^2 & \text{with probability } p=h_0/n^2,\\
    Z   & \text{with probability } 1-p.
   \end{cases}
\]
Its Bellman operator lies below $T$ by at most $p$ on $[0,1]$, so
$1-np\le \OPTon_n\le 1$, while
\[
 \OPToff_n=n^2\bigl[1-(1-p)^n\bigr]+(1-p)^n\E\Bigl[\max_{i\in[n]} Z_i\Bigr].
\]
Because $nh_0\le 1$, we have
$|\OPToff_n-\widetilde{\OPToff}_n|\le n^2\binom{n}{2}p^2+np\to 0$, and hence
$\OPTon_n/\OPToff_n\to 1/C=\Gamma^\star$. By Proposition~\ref{prop:bellman},
this upper bound applies to every admissible strategy, proving the equality
in~\eqref{main} for arbitrary distributions.
\end{proof}

\subsection{The rate of convergence}

Refining the construction in Proposition~\ref{prop:iid-limit} yields the
explicit $O(1/n)$ upper bound in Theorem~\ref{thm:finite}.

\begin{proof}[Proof of Theorem~\ref{thm:finite}]
The lower bound $\Gamma^\star+1/(800n)\le R_n$ follows from
Theorem~\ref{thm:transfer} applied to the offline maximum rule (together with
Proposition~\ref{prop:bellman}), and inclusion of the i.i.d.\ class gives
$R_n\le R_n^{\iid}$.

For the upper bound on $R_n^{\iid}$, reuse $u_j=u(j/n)$ and
$r_j=u_{j+1}^{1/n}$ from above, restart with $y_0=1$, and locally set
\[
 p=\frac{1}{n(n+1)^2},\qquad
 q_j=(1-p)r_j,\qquad
 y_{j+1}=q_j y_j,\qquad
 v_j=\sum_{k<j}y_k.
\]
Define the common CDF by
\[
 F(x)=\begin{cases}
       q_j & \text{if } x\in[v_j,v_{j+1})\ (0\le j<n),\\
       1-p & \text{if } x\in[v_n,\,v_n+y_n/p),\\
       1   & \text{if } x\ge v_n+y_n/p
      \end{cases}
\]
(placing the top atom of mass $p$ at $v_n+y_n/p$). Its Bellman operator sends
$v_n$ to $v_n+y_n$ and has successive increments $q_j y_j$, so backward
induction gives $\OPTon=v_n$.

Set $L=\sum_{j<n} y_j(1-u_{j+1})+ny_n$. Applying the union bound with pairwise
corrections to the top atom gives
$\OPToff\ge L-n^2 p y_n\ge L-np\,\OPTon$. Telescoping then yields
\[
 C\,\OPTon-L=\sum_{j<n}y_j[C-1+u_{j+1}+nu_j-nq_j u_{j+1}].
\]
Write $F_0=K+f$. Since $n(u_{j+1}-u_j)\ge F_0(u_j)$ (as $F_0$ is increasing)
and $n(1-r_j)\le -\log u_{j+1}$, each bracket is bounded above by
$f(u_{j+1})-f(u_j)+np$. Summing over $j$ gives
$C\,\OPTon-\OPToff\le 1+2np\,\OPTon$.

Next we lower bound $\OPTon$. For $x\in(0,u_{j+1}]$, the function
$\log F_0(x)+\log(u_{j+1})\int_0^x\frac{\dd t}{F_0(t)}$ has nonnegative
derivative, since $F_0'(x)=-\log x\ge -\log u_{j+1}$. Comparing the endpoints
$x=u_j$ and $x=u_{j+1}$ gives $F_0(u_j)\le r_j F_0(u_{j+1})$. Multiplying
these inequalities yields $y_j\ge (1-np)(1-\Gamma^\star)$ for each $j$. Keeping
$y_0=1$, we obtain
\[
 \OPTon=\sum_{j=0}^{n-1} y_j\ge 1+(n-1)(1-np)(1-\Gamma^\star)\ge (n+2)(1-\Gamma^\star),
\]
using $(n-1)np\le 1/2$ and $\Gamma^\star>0.74544$. Therefore
\[
 \frac{n(1-\Gamma^\star)(C\,\OPTon-\OPToff)}{\OPTon}\le\frac{n}{n+2}+\frac{2n(1-\Gamma^\star)}{(n+1)^2}\le 1.
\]
Multiplying by $\Gamma^\star \OPTon/\OPToff$ and using $\OPTon/\OPToff\le 1$
gives
$R_n^{\iid}\le \OPTon/\OPToff\le \Gamma^\star+\frac{\Gamma^\star}{n(1-\Gamma^\star)}<\Gamma^\star+\frac{3}{n}$.
\end{proof}

\subsection{Exact two-item competitive ratios}

\begin{proof}[Proof of Theorem~\ref{thm:two}]
We establish both exact identities for $n=2$ by matching lower bounds with
extremal instances.

\emph{General independent distributions ($R_2=4/5$).}
For the upper bound, let $X$ and $Y$ be independent with
\[
 \PP(X=0)=\PP(X=1)=\tfrac{1}{2},
 \qquad
 \PP\!\left(Y=\tfrac{1}{2}\right)=1-\epsilon,\quad
 \PP\!\left(Y=\tfrac{1}{2}+\tfrac{1}{2\epsilon}\right)=\epsilon.
\]
Both inspection orders achieve $\OPTon=1$, whereas $\OPToff=5/4-\epsilon/4$;
letting $\epsilon\downarrow 0$ gives $R_2\le 4/5$.

For the matching lower bound, let $X,Y\ge 0$ be arbitrary independent
variables and set
\begin{gather*}
 a=\E X,\qquad b'=\E Y,\qquad M=\max(a,b'),\\
 z=\min\bigl(\E[\min(X,b')],\,\E[\min(Y,a)]\bigr),\qquad
 d=\E[\min(X,Y)].
\end{gather*}
Then $\OPTon=a+b'-z$ and $\OPToff=a+b'-d$. By independence and the pointwise
inequality $\min(X,b')\min(Y,a)\le M\min(X,Y)$, taking expectations yields
$z^2\le Md$. Consequently,
\[
 \OPToff-\OPTon=z-d\le z-\frac{z^2}{M}\le\frac{M}{4}\le\frac{\OPTon}{4},
\]
so $\OPTon/\OPToff\ge 4/5$.

\emph{Identical distributions ($R_2^{\iid}=(2+\sqrt{2})/4$).}
For two i.i.d.\ copies normalized to mean $1$, put
$z=\int_0^1\PP(X>x)\dd x\in[0,1]$. Then
\[
 \OPTon=\E[\max(X,1)]=2-z,
 \qquad
 \OPToff=2-\E[\min(X_1,X_2)]=2-\int_0^\infty\PP(X>x)^2\dd x\le 2-z^2
\]
by Cauchy--Schwarz. Minimizing $(2-z)/(2-z^2)$ over $z\in[0,1]$ yields
$R_2^{\iid}\ge (2+\sqrt{2})/4$.

To approach this bound, set $r=2-\sqrt{2}$ and define $X$ by
\[
 \PP(X=0)=1-r,\qquad
 \PP(X=1)=r-\epsilon,\qquad
 \PP\!\left(X=1+\frac{1-r}{\epsilon}\right)=\epsilon.
\]
Then $\OPTon=2-r$ and $\OPToff=2-r^2-\epsilon(1-r)$, so letting
$\epsilon\downarrow 0$ yields $\OPTon/\OPToff\to(2-r)/(2-r^2)=(2+\sqrt{2})/4$.
\end{proof}

\subsection{Preserving the distribution of the maximum}

One might hope to prove Theorem~\ref{thm:main} by replacing an arbitrary
instance with an i.i.d.\ limit having the exact same distribution of the
maximum. The next proposition shows that this comparison fails already for
$n=2$, underscoring why heterogeneous instances cannot be reduced directly to
i.i.d.\ ones of the same maximum law.

\begin{proposition}[Failure of maximum-distribution i.i.d.\ comparison]\label{prop:max-law}
Let $X\sim\mathrm{Unif}\{0,1\}$ and $Y\sim\mathrm{Unif}\{1/2,3/2\}$ be
independent. Consider the $n$-item i.i.d.\ instance with CDF
$F_{\max(X,Y)}^{1/n}$, which has the exact same maximum distribution and
offline optimum $\OPToff=9/8$. Then $(X,Y)$ has optimal online value $\OPTon=1$,
whereas the $n$-item i.i.d.\ instance has optimal online value converging to
$3/2-\sqrt{3}/4>1$ as $n\to\infty$.
\end{proposition}
\begin{proof}
Taking $\epsilon=1/2$ in the construction of Theorem~\ref{thm:two} gives
$\OPTon=1$ and $\OPToff=9/8$ for $(X,Y)$. For the $n$-item i.i.d.\ instance
with CDF $F_{\max(X,Y)}^{1/n}$, set $\alpha=2^{-1/n}$; its Bellman operator is
\[
 T_\alpha(v)=\begin{cases}
   \alpha^2 v+\tfrac{3}{2}-\tfrac{\alpha}{2}-\alpha^2 & (v\in[\tfrac{1}{2},1]),\\
   \alpha v+(1-\alpha)\tfrac{3}{2}                    & (v\in[1,\tfrac{3}{2}]).
 \end{cases}
\]
Starting at $v=1/2$ produces the same first iterate as starting at $0$. The
first affine map has fixed point $1+1/(2(1+\alpha))\to 5/4$, so its iterates
cross $1$ at step $j$ with $j/n\to\log(3)/\log(4)$ and vanishing overshoot.
Applying the remaining $n-j$ steps of the second affine map yields a final
value converging to $3/2-\sqrt{3}/4>1$.
\end{proof}

\section{General distributions and rational hard instances}\label{sec:oracle}

We now prove the finite-query guarantee for arbitrary nonnegative
distributions (Theorem~\ref{thm:oracle}) and apply the same discretization to
the hard i.i.d.\ family of Section~\ref{end} to complete the rational-input
sharpness claim in Theorem~\ref{thm:main}.

\subsection{Finite query access to the distributions}

\begin{proof}[Proof of Theorem~\ref{thm:oracle}]
(Symbols $A,J,H,q_i,D,b$ are local to this section.) Let
$\OPToff\le A\le 2n\,\OPToff$, $J=3200n^2$, and
$H=6\cdot 3200\,n^3(J+2)J$. For each item $i$, request the $J$ cumulative
probabilities $F_{ik}=\PP(X_i<kA/J)$ ($1\le k\le J$) and the scaled tail
expectation $q_i=\E[(X_i-A)_+]/(JA)$. Each reply is an integer $b\in[0,H]$
satisfying $|b/H-x|\le 1/H$ for the queried quantity $x$. This requires
$n(J+1)$ nonadaptive replies of at most $39+7\lceil\log_2 n\rceil$ bits each.
Set $F_{i0}=0$ and $F_{i,J+1}=1$ with exact codes $0$ and $H$.

\emph{Step 1: Proxy distributions.}
Define the discretized variable $Z_i$ and proxy variable $Y_i$ by
\[
 Z_i=\frac{A}{J}\left\lfloor\frac{J\min(X_i,A)}{A}\right\rfloor,
 \qquad
 Y_i=\begin{cases}
   JA  & \text{with probability } q_i,\\
   Z_i & \text{with probability } 1-q_i
 \end{cases}
 \quad(\text{independently of } Z_i).
\]
Since $q_i\le\E X_i/(JA)\le\OPToff/(JA)\le 1/J$, the event of no replacement
across all $n$ items contributes at least $(1-n/J)\E[\max_i Z_i]$, while the
disjoint events with exactly one replacement contribute at least
$(1-n/J)\sum_i\E[(X_i-A)_+]$. The pointwise bound
\[
 \max_i X_i\le\max_i Z_i+\frac{A}{J}+\sum_{i=1}^n(X_i-A)_+
\]
therefore yields
\[
 \OPToff_Y=\E\Bigl[\max_i Y_i\Bigr]\ge\left(1-\frac{n}{J}\right)\!\left(\OPToff-\frac{A}{J}\right).
\]
Moreover, for every $0\le w\le A$, we have $\E[\max(Y_i,w)]\le\E[\max(X_i,w)]$
because replacement adds at most $q_i JA=\E[(X_i-A)_+]$ while
$Z_i\le\min(X_i,A)$.

\emph{Step 2: Rational table construction.}
For each reply code $b$, let $l(x)=\max(0,(b-1)/H)$ and
$u(x)=\min(1,(b+1)/H)$ be the clipped lower and upper endpoints. On scale $A$,
build a discrete rational distribution table $D$ by assigning probability mass
$l(q_i)$ to value $J$, probability mass
\[
 (1-u(q_i))\bigl[l(F_{i,k+1})-u(F_{ik})\bigr]_+
 \qquad\text{to value } \frac{k}{J}\quad (0\le k\le J),
\]
and moving all residual probability mass to $0$. Each retained atom mass
underestimates the corresponding proxy mass by at most $6/H$, so the scaled
offline optimum of $D$ satisfies
\[
 A\,\OPToff_D\ge \OPToff_Y-\frac{6An(J+2)J}{H}\ge\left(1-\frac{5}{3200n}\right)\OPToff,
\]
where the factor $5$ improves to $3$ when $A=\sum_i\E X_i$ (since then
$A\le n\,\OPToff$).

\emph{Step 3: Transfer of scaled thresholds.}
Run Theorem~\ref{thm:time} on the rational table $D$ to obtain a deterministic
permutation $\pi$ and its Bellman suffix values $B_D(\ell)$. We claim that for
every suffix $\ell$, the scaled value $w_\ell=A B_D(\ell)$ is bounded above by
the true suffix Bellman value $B_X(\ell)$ of $(X_1,\ldots,X_n)$ on the same
order. Indeed, moving probability mass to $0$ only decreases the Bellman
operator, so $A T_{D,i}(w/A)\le T_{Y,i}(w)\le T_{X,i}(w)$ for $0\le w\le A$.
Proceeding by backward induction from the empty suffix ($w_\varnothing=0$), we
obtain
\[
 w_\ell=A B_D(\ell)\le B_X(\ell)\le \OPToff\le A,
 \qquad
 w_{i\ell}\le\E\bigl[\max(X_i,w_\ell)\bigr].
\]
Thus, whenever rejecting item $i$ earns at least $w_\ell$ on the true
instance, applying the scaled threshold rule $X_i\ge w_\ell$ earns at least
$w_{i\ell}$.

By induction, executing $\pi$ with the scaled thresholds $\theta_k=w_{\ell_k}$
(where $\ell_k$ is the suffix after position $k$) on $(X_1,\ldots,X_n)$ earns
expected reward at least $A \OPTon_D\ge (\Gamma^\star+1/(800n))A\,\OPToff_D$.
Combining this with the lower bound on $A\,\OPToff_D$ yields
$(\Gamma^\star+1/(12800n))\OPToff$ for general $A\in[\OPToff,2n\,\OPToff]$,
and $(\Gamma^\star+1/(3200n))\OPToff$ when $A=\sum_i\E X_i$. With exact
queries and recomputed Bellman thresholds at $A=\sum_i\E X_i$, applying the
construction directly to the unrounded proxy $Y_i$ (using exact arithmetic on
the queried values) eliminates the $1/H$ rounding loss, and recomputed Bellman
thresholds on $\pi$ can only improve upon the scaled thresholds of $Y_i$,
yielding $(\Gamma^\star+1/(1600n))\OPToff$.
\end{proof}

\begin{remark}[Access assumptions]
Any positive estimate lying between $\sum_i\E X_i$ and $2\sum_i\E X_i$
provides a valid scale $A\in[\OPToff,2n\,\OPToff]$. Computing that scale and
answering the cumulative and tail queries are oracle operations on the given
distributions; the subsequent postprocessing uses only rational arithmetic and
online comparisons with rational multiples of $A$. Theorem~\ref{thm:oracle}
does not assign a running time to an unspecified representation of arbitrary
continuous or real-valued distributions.
\end{remark}

\subsection{Sharpness for rational inputs}

Applying the finite-query discretization of Theorem~\ref{thm:oracle} to the
extremal i.i.d.\ family of Theorem~\ref{thm:finite} yields explicit
finite-support rational hard instances.

\begin{proposition}[Rational finite-support hard instances]\label{prop:rat-hard}
For every $n\ge 1$, there is an $n$-item i.i.d.\ instance with rational values
and probabilities---each distribution supported on at most $J+2$ points, with
probability denominators dividing $H^2$ and values in $[0,J]$ with
denominators dividing $J$ (where $J=3200n^2$ and
$H=6\cdot 3200\,n^3(J+2)J$)---whose optimal competitive ratio satisfies
$\OPTon/\OPToff<\Gamma^\star+3/n$.
\end{proposition}
\begin{proof}
Apply the discretization of Theorem~\ref{thm:oracle} to the hard i.i.d.\
family from the proof of Theorem~\ref{thm:finite}, using identical replies
across all $n$ items at scale $A=\sum_i\E X_i$. By the suffix-value domination
in Step~3 of Theorem~\ref{thm:oracle}, the scaled online optimum cannot
increase ($A \OPTon_D\le \OPTon$), while
$A\,\OPToff_D\ge(1-3/(3200n))\OPToff$. Since $\Gamma^\star/(1-\Gamma^\star)<2.95$,
the discretized rational table has ratio
\[
 \frac{\OPTon_D}{\OPToff_D}
 \le\frac{\Gamma^\star+\Gamma^\star/[n(1-\Gamma^\star)]}{1-3/(3200n)}
 <\Gamma^\star+\frac{3}{n}.
\]
The support size and denominator bounds follow directly from the construction
of $D$.
\end{proof}

\begin{proof}[Completion of the proof of Theorem~\ref{thm:main}]
Theorem~\ref{thm:transfer} applied to the offline maximum rule gives an
admissible online strategy $(\pi,\tauon)$ achieving
$\E[X_{\pi(\tauon)}]\ge (\Gamma^\star+1/(800n))\OPToff$. By
Proposition~\ref{prop:bellman}, for every fixed permutation the Bellman
threshold strategy dominates any randomized stopping time, and averaging over
the random order yields a deterministic permutation $\pi$ and threshold vector
$\boldsymbol\theta$ attaining
$\E[X_{\pi(\tau_{\pi,\boldsymbol\theta})}]\ge (\Gamma^\star+1/(800n))\OPToff$.

For the matching upper bound on rational inputs, given any $c>\Gamma^\star$,
choose $n>3/(c-\Gamma^\star)$. Proposition~\ref{prop:rat-hard} produces a
single finite-support rational i.i.d.\ instance with
$\OPTon/\OPToff<\Gamma^\star+3/n<c$, defeating every admissible strategy.
\end{proof}

\section{Further questions}

Our estimates determine the order of $R_n-\Gamma^\star$ up to constant factors,
leaving open its exact leading coefficient: does $n(R_n-\Gamma^\star)$ converge
to a limit as $n\to\infty$, and if so, does that limit coincide with the
corresponding limit for i.i.d.\ distributions? Theorem~\ref{thm:two} and
Proposition~\ref{prop:max-law} show that any proof of such an asymptotic
equality cannot rely on a universal finite-$n$ equality (which already fails
at $n=2$) or on reducing an instance to an i.i.d.\ one with the same
distribution of the maximum.

On the algorithmic side, it remains open whether the number of switches of the
overloaded item in the binary-search procedure of
Proposition~\ref{prop:confluence} can be bounded more sharply than the
single-block update bound~\eqref{steps}. Finally, three distinct approaches
within the arrival-time framework now achieve $\Gamma^\star$---local allocation
kernels~\cite[v2]{pt26}, fixed-point speed balancing~\cite{singhal26}, and
tangent-based weight adjustment---and each currently relies on a
computer-assisted verification step; it would be interesting to know whether
combining ideas across these approaches yields a tighter finite-$n$ constant
or a purely analytic proof.

\appendix
\section{An integer certificate for the weighted inequality}\label{app:cert}

To verify the finite grid inequality~\eqref{price}, run
\file{python3 -B tangent_rational.py} with Python~3.10 or later. The program
uses exact rational arithmetic and directed integer rounding at scale
$Q=10^{20}$; it requires only the Python standard library and no external input
files. Notably, the priority key~\eqref{key} depends on none of the
verification data.

\subsection{Root and exponentials}

For a trial value $z$ of $\Gamma^\star$, write $f(v)=v(1-\log v)$ and expand
the defining integral~\eqref{eq:K-def} as
$z\sum_{k\ge 0}z^k\int_0^1(1-f)^k\dd v$. Iterated adjacent (binomial) differences of the moments
$\int_0^1 f^k\dd v=\sum_{i=0}^k k!/[(k-i)!(k+1)^{i+1}]$ give the required
coefficients. The remainder after $132$ terms is at most $4(3/4)^{133}$ for
the trial values used. Variables \file{G} and \file{J} enclose $\Gamma^\star$
at scale $Q$. The program brackets $e^{-1/4096}$ by its degree-five and
degree-six Taylor sums, multiplies the interval outwards for integer powers,
and takes reciprocals for positive exponents. For a residual distance
$\varepsilon\ge 0$, it uses
$1-\varepsilon\le e^{-\varepsilon}\le 1-\varepsilon+\varepsilon^2/2$. In the
vertex bound, it rounds $BxV_*$ down and caps it at $26$.

\subsection{Time and position grids}

The code builds the positive position nodes \file{X} by incrementing the
square root by $0.01(1+x/4)$ rounded down to a multiple of $10^{-6}$ and
squaring exactly, clipping at $42$. The list \file{S} stores the time nodes.
On each of $512$ equal subintervals of each time interval, \file{density}
bounds $s,F,w$ separately by their endpoint enclosures. Multiplying these
bounds for $w^2 sF$ and $w^2 sF^2$ by the exact integrals of the nonnegative
linear hat basis functions yields upper bounds for $\omega_j$ and two-sided
bounds for $\tau_j$. The flux term $\sum_j\tau_j(v_j-1)/a$ in~\eqref{price}
uses whichever endpoint of the $\tau_j$ enclosure is conservative for the sign
of $(v_j-1)/a$.

The function \file{offset} returns $\delta$ in units of $1/4096$. Its
inequalities ensure that overlapping time and position intervals use zero, and
otherwise the offset moves toward the other interval by at most the gap.
Function \file{prepare} stores lower bounds on the two coefficients of $xV_0$
as an affine function of $v_j$ in $xV_0=xe^\delta v_j+\delta+(1+s_j)(1-e^\delta)$
for each extreme offset; since $v_j>0$, lower coefficients suffice. It stores $100P_j$ and $100L_j$ at scale
$Q$.

\subsection{Bounding all ranks}

Function \file{slope} evaluates~\eqref{inverse} with an upper integer square
root. The list \file{cuts} stores lower bounds on $xM_{jx}$ at scale $Q^2$. To
include a final rank $\bar e$ inside a column, the code interpolates $xM_{jx}$
linearly in $x$ there. With the resulting position nodes, the minimum at each
rank $r$ is
\[
 m_j=\min\!\left(\min_{x\le r} M_{jx},\quad
                 \min_{x\ge r}\frac{xM_{jx}}{r}\right).
\]
The checker computes suffix minima of \file{cuts} and prefix minima after
dividing by position; initializing the latter at $100$ can only weaken the
lower bound. In \file{charge}, it sums the positive parts using upper masses
and subtracts $\Gamma^\star D_a$ using lower bounds.

\subsection{Output}

The program covers $256$ positive positions, $376$ time nodes, and $1227$
closed weight intervals. The largest upper bound on the left-hand side
of~\eqref{price} is
\[
 \boxed{-564971748212158244/10^{20}<-0.005}
\]
at interval $1083$, counting from zero. Every terminating decimal in an
inequality denotes an exact rational number. The accompanying source contains
the complete integer checker.

\subsection{A second certificate}

The optional script \file{audits/run_rational.py} independently verifies the
scalar bound using interval endpoints in $q$. Replacing $H$ by a cell lower
bound and replacing $x$ in $q/(ax)$ by the cell's left endpoint makes the cost
piecewise convex in $q$. A separate integer computation over $1517$ weight
intervals gives the upper bound $-99459737352/2^{44}<-0.005$, with details in
\file{audits/rational_direct.md}.

\section{Scope of the formal verification}\label{app:lean}

\paragraph{Formal statements.}
The file \file{Statement.lean} defines observations, the offline maximum, the
Bellman recursion, reward, and admissible histories. The lower bound in
\file{Review.sharp} chooses a complete order outside the observation integral.
The upper bound first chooses an i.i.d.\ input, then quantifies over seed
spaces, orders, and stopping decisions. The ratio defined by the positive root of~\eqref{eq:K-def}
satisfies
\[
 0.7454403321142356<\Gamma^\star<0.7454403321142357.
\]

\paragraph{The weighted inequality.}
The $149$ closed ranges in \file{Join.lean} establish \file{Verify.scalar} by
checked integer comparisons and interval bounds. This supplies the hypothesis
in \file{Weighted.lean} for finite offline maximum selection probabilities. Its
application in \file{Results.lean} requires no external certificate from the
caller. Sections~\ref{sec:cost}--\ref{sec:grid} and Appendix~\ref{app:cert}
provide a separate certificate for the same priority; their grid and numerical
margins are specific to that derivation, and the Lean argument does not invoke
either external checker.

\paragraph{Complexity.}
The reference solver returns a permutation and thresholds. For a uniform
constant $C_0$, its direct arithmetic comparison tree costs at most
$C_0(n+k+1)^{13}$ operations along a path for $k$ padded rows per marginal
(allowing tree-node constants that depend on $(n,k)$ and the discrete branch).
Lean bounds the numerators and denominators of labels, loads, conditional
comparisons, and values.

\paragraph{Interpretation.}
The independent seed in the model is integrated against its own distribution.
The model correspondence, the extension to arbitrary offline selection
probabilities in Theorem~\ref{thm:transfer}, and the uniform bit-complexity
argument in Section~\ref{sec:compute} require mathematical arguments outside
the statement of \file{Review.sharp}. The separate integer computations in
Appendix~\ref{app:cert} verify finite inequalities for the analytic proof,
whereas the Lean proof for offline maximum selection probabilities checks its
own inequalities internally. The example in Figure~\ref{demo} illustrates the
implementation only.

\paragraph{Reproduction.}
The supplementary files contain the integer checkers and the Lean project. In
the latter, use Lean~4.19.0 with the dependency versions pinned in
\file{lake-manifest.json}. After restoring the dependencies, run
\begin{verbatim}
  lake build OrderSelection
  lake env lean -DwarningAsError=true Statement.lean
  lake env lean -s 65536 --run Replay.lean OrderSelection
\end{verbatim}
The last command starts from external imports and replays the safe local
declarations in the Lean kernel. It checks repeated theorem names under fresh
names when their types agree, and excludes unsafe and partial compiler
helpers. Because it uses the same kernel as the original elaboration, it does
not provide a second implementation of the kernel.
\end{document}